\documentclass[prc,reprint,amsmath,amssymb,aps,superscriptaddress,nofootinbib]{revtex4-2}

\usepackage{graphicx}
\usepackage{bm}
\usepackage{booktabs}
\usepackage{xcolor} 
\usepackage{hyperref}

\newcommand{\GeV}{\,\mathrm{GeV}}
\newcommand{\MeV}{\,\mathrm{MeV}}
\newcommand{\fm}{\,\mathrm{fm}}
\newcommand{\pT}{p_{\mathrm{T}}}
\newcommand{\mT}{m_{\mathrm{T}}}
\newcommand{\pTp}{p_{\mathrm{T}}^{\mathrm{pair}}}
\newcommand{\Npairs}{N_{\mathrm{pairs}}}
\newcommand{\Ncoll}{N_{\mathrm{coll}}}
\newcommand{\Ncm}{N_{\mathrm{cm}}}
\newcommand{\DDs}{D\bar D^{*}}
\newcommand{\PsiB}{\Psi_{\mathfrak B}}
\newcommand{\CB}{C_{\mathfrak B}}
\newcommand{\Bx}{\mathcal{B}_X}
\newcommand{\Bpsi}{\mathcal{B}_\psi}
\newcommand{\e}[1]{\times10^{#1}}

\begin{document}

\title{A molecular \texorpdfstring{$X(3872)$}{X(3872)} cannot be enhanced in Pb--Pb collisions}

\author{N\'estor Armesto}
\affiliation{Instituto Galego de F\'{\i}sica de Altas Enerx\'{\i}as (IGFAE), Universidade de Santiago de Compostela, 15782 Santiago de Compostela, Galicia, Spain}

\author{Giulio Cianti}
\affiliation{Dipartimento di Fisica, Sapienza Universit\`a di Roma,
Piazzale Aldo Moro 2, I-00185 Roma, Italy and
INFN Sezione di Roma, Piazzale Aldo Moro 2, I-00185 Roma, Italy}

\author{Miguel \'Angel Escobedo}
\affiliation{Departament de F\'{\i}sica Qu\`antica i Astrof\'{\i}sica and Institut de Ci\`encies del Cosmos, Universitat de Barcelona, Mart\'{\i} i Franqu\`es 1, 08028 Barcelona, Catalonia, Spain}

\author{Elena G. Ferreiro}
\affiliation{Instituto Galego de F\'{\i}sica de Altas Enerx\'{\i}as (IGFAE), Universidade de Santiago de Compostela, 15782 Santiago de Compostela, Galicia, Spain}

\author{Davide Germani}
\affiliation{Dipartimento di Fisica, Sapienza Universit\`a di Roma,
Piazzale Aldo Moro 2, I-00185 Roma, Italy and
INFN Sezione di Roma, Piazzale Aldo Moro 2, I-00185 Roma, Italy}

\author{V\'{\i}ctor L\'opez-Pardo}
\affiliation{Instituto Galego de F\'{\i}sica de Altas Enerx\'{\i}as (IGFAE), Universidade de Santiago de Compostela, 15782 Santiago de Compostela, Galicia, Spain}

\author{Emiliano Nebbia}
\affiliation{Dipartimento di Fisica, Sapienza Universit\`a di Roma,
Piazzale Aldo Moro 2, I-00185 Roma, Italy and
INFN Sezione di Roma, Piazzale Aldo Moro 2, I-00185 Roma, Italy}

\author{Alessandro Pilloni}
\affiliation{Dipartimento di Scienze Matematiche e Informatiche, Scienze Fisiche e
Scienze della Terra, Università degli Studi di Messina, Viale Ferdinando Stagno d'Alcontres 31, I-98166 Messina, Italy
and INFN Sezione di Catania, Via Santa Sofia 64, I-95123 Catania, Italy}

\author{Antonio D. Polosa}
\affiliation{Dipartimento di Fisica, Sapienza Universit\`a di Roma,
Piazzale Aldo Moro 2, I-00185 Roma, Italy and
INFN Sezione di Roma, Piazzale Aldo Moro 2, I-00185 Roma, Italy}

\author{Giacomo Recine}
\affiliation{Center for Cosmology and Particle Physics, Department of Physics, New York University,
New York, NY 10003, USA}

\author{Lorena Rodr\'{\i}guez-Lamas}
\affiliation{Instituto Galego de F\'{\i}sica de Altas Enerx\'{\i}as (IGFAE), Universidade de Santiago de Compostela, 15782 Santiago de Compostela, Galicia, Spain}

\date{\today}

\begin{abstract}
The CMS collaboration has measured the $X(3872)$-to-$\psi(2S)$ yield ratio in Pb--Pb
collisions at $15\le\pT\le50\GeV$, with a central value about ten times larger than
in $pp$, suggesting an $X(3872)$ nuclear modification factor above one. We show
that a loosely bound $\DDs$ molecule cannot do this. At these $\pT$ the molecule forms
in vacuum, long after the fireball has dissolved, so the medium cannot act on its
binding: all that matters is how many $D\bar D^{*}$ pairs emerge with small relative
momentum. Pairs born at the same hard vertex can only be depleted by the medium, which
pushes them out of the $\pT$ window and smears their relative momentum away from
threshold. Pairs from different vertices, however abundant in central collisions, are
too rarely close in momentum to matter. Under general assumptions this yields an upper
bound: a molecular $X(3872)$ cannot be less suppressed than open charm at the same
$\pT$, so its nuclear modification factor lies well below one. Semi-analytic estimates
and simulations with the parton and hadron cascade model PACIAE, which reproduces the
measured prompt $D^{0}$ spectra, confirm the bound. A measurement of the
$X(3872)/D^{0}$ ratio in Pb--Pb at the level of tens of percent would be decisive:
for a molecule, it must fall well below its $pp$ value.\end{abstract}
\maketitle

\section{Introduction}
\label{sec:intro}

The nature of exotic hadronic states lies at the core of present discussions on the strong interaction~\cite{Gross:2022hyw,Chen:2022asf,Maiani:2022psl,Husken:2024rdk, BRAMBILLA20201}. Concerning the particle in which we are interested in this work, the $X(3872)$, its mass lies within $0.1\MeV$ of the
$D^{0}\bar D^{*0}$ threshold, which suggests a loosely bound $\DDs$ molecule~\cite{Braaten:2003he,Guo:2017jvc}, but compact
configurations have also been proposed~\cite{Maiani:2004vq,Braaten:2014qka,Esposito:2016noz,Maiani:2022qze,Armesto:2024zad,Germani:2025mos}. 
Studying the $X(3872)$ in high-multiplicity $pp$ events, as well as in cold and hot nuclear matter, offers
the opportunity to study its nature~\cite{ExHIC:2010gcb,Zhang:2020dwn,Esposito:2020ywk,Paryev:2024gxj,Armesto:2025usb}. Specifically, the two pictures, molecular or compact, respond differently
to the medium created in heavy-ion collisions, so the yield of the $X(3872)$ in Pb--Pb relative
to $pp$ help to discriminate between them.

The CMS collaboration measures the production of the $X(3872)$ relative to that of the $\psi(2S)$ in Pb--Pb collisions at $\sqrt{s_{NN}}=5.02$~TeV~\cite{CMS:2021PbPb},
both reconstructed in the same final state $J/\psi\,\pi^{+}\pi^{-}$. The observable
is the ratio of the two cross sections times their branching fractions into that
state,
\begin{equation}
  \rho\equiv\frac{\sigma(X)\,\Bx}{\sigma(\psi(2S))\,\Bpsi},
  \qquad
  \begin{aligned}
    \Bx&=\mathcal B(X\to J/\psi\,\pi^{+}\pi^{-}),\\
    \Bpsi&=\mathcal B(\psi(2S)\to J/\psi\,\pi^{+}\pi^{-}) \, .
  \end{aligned}
  \label{eq:rhodef}
\end{equation}
For $15\le\pT\le50\GeV$, the measured value is $\rho^{\rm PbPb}=1.08\pm0.49\,(\text{stat})\pm0.52\,(\text{syst})$, about ten times the $pp$
value~\cite{ATLAS:2016kwu}, $\rho^{pp}\approx0.10$--$0.13$, which points to an enhancement of the $X(3872)$ nuclear modification factor above one,
$R_{AA}(X)\approx1.5$.

In this work, we argue that,
if the $X(3872)$ is a loosely bound $\DDs$ molecule, its yield is controlled
by the number of charm-meson pairs close to threshold, leading to a nuclear modification factor well below data.

In Sec.~\ref{sec:formation} we will show that, at the $\pT$ of interest, the molecule forms in vacuum, long after the fireball is gone. The probability $P$ that a near-threshold pair ends up as a molecular $X(3872)$ is therefore the same in both systems, $pp$ and Pb--Pb, and comparing Pb--Pb with $pp$ becomes a counting problem.

In Sec.~\ref{sec:pp} we will develop our calculation for the $pp$ reference. In $pp$ collisions, each hard vertex produces a single $c\bar c$ pair, so the
number of $D\bar D^{*}$ pairs follows from the measured $D^{0}$ yield and the charm fragmentation fractions. Combining it with the measured $X(3872)$ yield, we obtain the number of $X(3872)$ per $D\bar D^{*}$ pair, $R^{pp}\approx1.1\times10^{-2}$ at $\pT>15\GeV$.

In Pb--Pb, combinatorial pairs built from mesons of two different hard vertices appear as well. In Sec.~\ref{sec:MC} we develop a toy Monte Carlo which gives the fraction $F$ of such uncorrelated pairs that, simultaneously, have high pair transverse momentum and lie close to the threshold, the latter being measured by the momentum $p^{*}$ of either meson in the pair rest frame. This fraction is also obtained analytically. Combining it with the $X(3872)$ yield in $pp$ collisions, this bounds their contribution to the nuclear modification factor of the $X(3872)$, calculated in Sec.~\ref{sec:raa} where we derive the bound and compare it with the data. The bound so obtained is $\Delta R_{AA}^{\rm comb}\lesssim4.7\times10^{-6}$ for $p^{*}\le25\MeV$ and $\Delta R_{AA}^{\rm comb}\lesssim7.3\times10^{-3}$ for $p^{*}\le0.3\GeV$, well below one. The cross-vertex channel contribution is therefore negligible: it cannot produce the enhancement that
a charm-rich central collision might suggest. Pairs produced at a single vertex, in turn,
can only be depleted by the medium. Together, these two statements give our central
result: at the same $\pT$, a molecular $X(3872)$ is suppressed in Pb--Pb at least as
much as open charm, $R_{AA}(X)\lesssim R_{AA}(D^{0})\approx0.4$.

Finally, Sec.~\ref{sec:conclusions} summarizes these results. Technical details and the study performed with the PACIAE event simulator~\cite{Sa:2011ye,Lei:2023srp,Lei:2024kam} are presented in the Appendices.

\section{Formation outside the fireball}
\label{sec:formation}

At the transverse momenta measured by CMS, the $X(3872)$ forms long after the medium has
disappeared. Using $m_{D^{0}}=1864.84 \pm 0.04\MeV$, $m_{D^{*0}}=2006.86 \pm 0.05\MeV$ and
$m_X=3871.64\pm0.06\MeV$~\cite{ParticleDataGroup:2026mpi},
\begin{equation}
  B = m_{D^{0}}+m_{D^{*0}}-m_X = 0.06\pm0.09\MeV,
  \label{eq:B}
\end{equation}
so the state sits on the $D^{0}\bar D^{*0}$ threshold within the errors, and $B\le0.1\MeV$ within one standard deviation.
A pair can bind into the $X(3872)$ only if its relative momentum is of the order of the
binding momentum, $p^*\lesssim\sqrt{2\mu B}$, where $p^{*}$ is the momentum of either
meson in the rest frame of the pair and $\mu$ is the reduced mass of the pair. Its energy then lies
within $\sim B$, and resolving the bound state from the continuum
takes, according to the uncertainty principle, a time $\tau\sim1/(2B)$ in the rest frame of the pair. This is also the period of one
orbit, $R/v=(1/\sqrt{2\mu B})(\mu/\sqrt{2\mu B})=1/(2B)$. In the laboratory the time is
dilated by the boost $\gamma=\pT/m_X\simeq4$--$13$ in the CMS range. Since
$\tau\propto1/B$, taking $B=0.1\MeV$ we get an estimate of the shortest formation time compatible with
the data,
\begin{equation}
  \tau\sim\frac{\gamma}{2B}\gtrsim4\times10^{3}\fm/c,
\end{equation}
while the fireball, including the hadronic phase, lives
$\tau_F\sim10$--$20\fm/c$~\cite{ALICE:femto}. Hence,
\begin{equation}
  \tau\gg\tau_F
  \label{eq:tauhierarchy}
\end{equation}
 over the whole measured $\pT$ range. 

While the details of how the molecule forms are hidden in the unknown potential, the coalescence model assumes that, if the relative momentum between constituents is smaller than a $p^{*}_{\max}$, the molecule forms~\cite{Butler:1963pp,Schwarzschild:1963zz,Gustafson:1993mm,Marietti:2022jil,Liu:2022vbg}. 
For
$B=0.1\MeV$ and $\mu\simeq0.97\GeV$, the molecular scale is
$p^{*}=\sqrt{2\mu B}\simeq14\MeV$. We use two upper limits $p^{*}_{\max}$ in what
follows: $25\MeV$, the molecular window itself~\cite{Bignamini:2009sk,Bignamini:2009fn,Esposito:2017qef}, and $0.3\GeV$, a deliberately
generous factor $12$ above it, suggested by~\cite{Artoisenet:2010uu,Albaladejo:2017blx}.

The picture is thus the following. In the collision many $c\bar c$ pairs
are produced in hard vertices, and their quarks cross the quark--gluon plasma; at
hadronization they end up, among other hadrons, in $D^{0}$ and $\bar D^{*0}$ mesons.
A $D^{0}$ and a $\bar D^{*0}$, from the same $c\bar c$ pair or from different ones, can
then meet and, only after the time $\tau$, long after they have left the fireball,
bind into the $X(3872)$ (molecular coalescence).
Until its formation time $\tau$, there is no molecule to speak of. At the onset of coalescence,
the pair is a superposition of the bound state and the near-threshold continuum,
\begin{equation}
  \Psi=\CB\,\PsiB+\int C_E\,\Psi_E\,dE.
\end{equation}
The continuum components spread with $v=\sqrt{2E/\mu}$, while the bound component stays
put. The slowest continuum ones, with $E\sim B$, still overlap the region
$\Delta x\sim1/\sqrt{2\mu B}$ and leave it only after $t\sim\Delta x/v\sim1/(2B)$. Before
that, the molecule is a would-be $X(3872)$, unresolvable from the continuum.

This settles the question of the binding of the $X(3872)$ in the medium. Whether a molecule survives in the hot hadron
gas is the snowball-in-hell problem~\cite{Esposito:2015snowball}, but at high $\pT$ it
does not arise: due to the hierarchy of Eq.~\eqref{eq:tauhierarchy}, the medium is gone before the
molecule exists. Even if  the medium were maximally
destructive, driving the bound component to zero, $\CB\to0$, this would not remove the
$X(3872)$. A pair $D$ and $\bar D^{*}$ could survive the medium, leave the fireball as ordinary
mesons, free-stream, and bind in vacuum with exactly the same probability $P$ that they would
have in $pp$, since the binding has not yet taken place when the medium disappears.
Two consequences follow, and both are used below. The probability $P$ cancels in any
Pb--Pb to $pp$ ratio, and the only system-dependent quantity left is the number of
near-threshold $D\bar D^{*}$ pairs that leave the medium, which in Pb--Pb includes pairs
whose two mesons come from different hard vertices.

\section{The \texorpdfstring{$pp$}{pp} reference}
\label{sec:pp}

We estimate the number of $X(3872)$
per $\DDs$ pair produced in $pp$ collisions,
\begin{equation}
  R^{pp}\equiv\left.\frac{N_X^{pp}}{N_{\DDs}^{pp}}\right|_{\pT>15\GeV,\;|y|<1},
  \label{eq:rppdef}
\end{equation}
taken over the whole yield, with no near-threshold selection. The estimate
proceeds in four steps.

First, we need the measured cross section ratio to $X(3872)$ per $\psi(2S)$. We estimate it
 using
$\rho^{pp}\approx0.10$~\cite{ATLAS:2016kwu} and removing the branching fractions:
\begin{equation}
  \frac{\sigma(X)}{\sigma(\psi(2S))}=\rho^{pp}\,\frac{\Bpsi}{\Bx}
  \approx0.10\times\frac{0.348}{0.043}\approx0.81,
  \label{eq:XoverPsi}
\end{equation}
where we have used $\Bpsi=(34.78\pm0.33)\%$ and $\Bx=(4.3\pm1.4)\%$~\cite{ParticleDataGroup:2026mpi}.

Second, we calculate the $X(3872)$ per $D^{0}$ yield from the $X(3872)$ per $\psi(2S)$ one.
To do so, we multiply the $X/\psi(2S)$ production ratio by the prompt $\psi(2S)/D^0$ yield ratio in the same window, $15<\pT<50\GeV$ and $|y|<1$. For the latter ratio we use the ATLAS $\psi(2S)$ spectrum in $pp$ collisions at $5.02$~TeV~\cite{ATLAS:2017prf}. We combine the two central rapidity bins, taking the density in $0.75<|y|<1$ to equal its average over $0.75<|y|<1.5$. The measured bins correspond to transverse momenta from $16$ to $40\GeV$. A power-law fit to the bin averages, $d\sigma/d\pT\propto\pT^{-n}$ with $n=5.2\pm0.3$, determines the fraction of the $12$--$16\GeV$ bin above $15\GeV$ and the extrapolation from $40$ to $50\GeV$; these contributions  account for $26\%$ and $1\%$ of the total integral, respectively. Dividing by $\mathcal B(\psi(2S)\to\mu^+\mu^-)=(8.0\pm0.6)\times10^{-3}$ ~\cite{ParticleDataGroup:2026mpi} gives a central value for the prompt production cross section $I_\psi=3.37$~nb. The CMS prompt $D^0$ spectrum~\cite{CMS:D0pp5}, instead, covers the full window and gives the central value $I_D=0.791\,\mu{\rm b}$ for the charge average $(D^0+\bar D^0)/2$. Thus $\psi(2S)/D^{0}=(4.26\pm0.79)\times10^{-3}$, including statistical, systematic, normalization and branching-fraction uncertainties.
With Eq.~\eqref{eq:XoverPsi},
\begin{equation}
	\frac{N_X^{pp}}{N_{D^0}^{pp}}
	= \frac{\sigma(X)}{\sigma(\psi(2S))}\,\frac{N_{\psi(2S)}^{pp}}{N_{D^{0}}^{pp}}
	= 0.81\times 0.0043
	\simeq 3.5\times10^{-3}.
	\label{eq:XoverD0}
\end{equation}

Third, we need to go from $D^{0}$ counts to pair counts. Let $f(c\to h)$ denote a charm fragmentation fraction, the probability that a charm quark hadronizes into the species $h$, and consider
\begin{eqnarray}
  f_D\equiv f(c\to D^{0})&\approx&0.391,
  \nonumber\\
  f_{D^{*}}\equiv f(c\to D^{*0})&\approx&0.155
  \label{eq:fragfrac}
\end{eqnarray}
as measured by ALICE in $pp$ collisions at $5.02$~TeV~\cite{ALICE:charmxsec}.\footnote{$f(c\to D^{0})=0.391^{+0.030}_{-0.042}$,
$f(c\to D^{+})=0.173^{+0.025}_{-0.028}$,
$f(c\to D_s^{+})=0.073^{+0.021}_{-0.015}$ and
$f(c\to D^{*+})=0.155^{+0.043}_{-0.022}$, with statistical and systematic
uncertainties added in quadrature, and $f(c\to D^{*0})=f(c\to D^{*+})$ by isospin. To be conservative, we do not subtract the feed-down contribution from $D^*$ to $D^0$, which would lead to even stronger conclusions.}. These values are below the $e^{+}e^{-}$
and $ep$ averages~\cite{Lisovyi:2015uqa}, because in $pp$ collisions a larger fraction
of charm quarks hadronizes into baryons; the mesons $D^{0,\pm}$ and $D_s^+$ take together $f_m\approx0.64$. \footnote{The measurement of Ref.~\cite{ALICE:charmxsec} is inclusive: the fractions of the
ground states $D^{0}$, $D^{+}$ and $D_s^{+}$ contain the mesons from the decays of
excited states, $D^{*}$ included.} A single hard vertex produces one $c$ and one
$\bar c$; it yields a $\DDs$ pair when one of the two fragments to a ground-state
$D$ and the other to a $D^{*}$. Either member may be the one giving the $D^{*}$,
whence the factor two in
\begin{equation}
  \frac{N_{\DDs}^{pp}}{N_{D^{0}}^{pp}}=\frac{2f_Df_{D^{*}}}{f_D}=2f_{D^{*}}\approx0.31.
  \label{eq:pairsoverD0}
\end{equation}

Finally, we compute the ratio. Dividing Eq.~\eqref{eq:XoverD0} by
Eq.~\eqref{eq:pairsoverD0}, since both are normalized to the same $D^{0}$ count,
\begin{equation}
  R^{pp}=\frac{N_X^{pp}/N_{D^{0}}^{pp}}{N_{\DDs}^{pp}/N_{D^{0}}^{pp}}=\frac{3.5\times10^{-3}}{0.31}\approx1.1\times10^{-2};
  \label{eq:rpp}
\end{equation}
that is, one $X(3872)$ per $\sim90$ $\DDs$ pairs. Its uncertainty is about $50\%$, from
the $33\%$ uncertainty on $\Bx$, the $\pT$ dependence of $\rho^{pp}$, and the
$\approx20\%$ uncertainties on $\psi(2S)/D^{0}$ and on $f_{D^{*}}$.

$R^{pp}$ is used once, in Sec.~\ref{sub:comb}. There it becomes a requirement on
vacuum charm correlations: for a molecular $X(3872)$, at least a fraction $R^{pp}$ of the
same-vertex $\DDs$ pairs must be near threshold.

\section{Toy model Monte Carlo for uncorrelated charm-meson pairs
}
\label{sec:MC}
We construct a toy Monte Carlo to determine the fraction of uncorrelated $D\bar D^*$ pairs that simultaneously satisfy the transverse-momentum and near-threshold requirements relevant for $X(3872)$ production. The only input is the measured single-particle charm-meson spectrum in Pb–Pb collisions. Particles are generated independently, so all pairs formed in the simulation are combinatorial by construction.

Concerning the single particle distributions,
the measured $\pT$ distributions of prompt $D$ mesons in Pb--Pb collisions are well described over the whole measured range
by the L\'evy--Tsallis (or Tsallis--Pareto) form, which has two parameters, and the Monte
Carlo samples these fits directly. Charm mesons of a common mass $m=1.9\GeV$ are
generated from
\begin{equation}
  f(\pT)=\mT\,\pT\left[1+\frac{\mT-m}{nT}\right]^{-n},
  \label{eq:levy}
\end{equation}
with $\mT=\sqrt{\pT^2+m^2}$, in the range $0\le\pT\le40\GeV$, where $T$ is an effective slope and $n$ a power-law index.
The parameters $T$ and $n$ are obtained from  fits to D-meson spectra in Ref.~\cite{Su:2021tsallis}. We take $T=0.20$ GeV and $n=6.3$, corresponding to central Pb–-Pb collisions at 5.02 TeV (see Appendix~\ref{app:code} for details).
These measured spectra are the ones we need: they describe the charm
mesons after hadronization, and it is from these mesons that a molecule is formed (Sec.~\ref{sec:formation}).
Particles are drawn
independently of one another, so every pair in the sample is a combinatorial pair by
construction.

The next step is to consider the pair kinematics. For a pair of generated particles $i$ and $j$, we form the
invariant mass squared, the momentum $p^{*}$ of either particle in the pair rest
frame, and the transverse momentum of the pair as a whole:
\begin{align}
  s&=(E_i+E_j)^{2}-|\bm{p}_i+\bm{p}_j|^{2},\notag\\
  p^{*}&=\tfrac12\sqrt{s-4m^{2}},\notag\\
  \pTp&=|\bm{p}_{\mathrm{T},i}+\bm{p}_{\mathrm{T},j}|.
  \label{eq:Q}
\end{align}
For two particles of equal mass $m$, the second line is exactly the momentum of
either one in the pair rest frame.

Two thresholds $p^{*}_{\max}$ bracket the physics, as indicated in
Sec.~\ref{sec:formation}. The molecular scale is $p^{*}=\sqrt{2\mu B}\approx14\MeV$ for
$B=0.1\MeV$, so $p^{*}_{\max}=25\MeV$ is the tightest cut that comfortably contains it.
The loose cut $p^{*}_{\max}=0.3\GeV\simeq2m_\pi$ is well beyond the range of one-pion
exchange. It counts every pair that is
near threshold in any strong-interaction sense and is deliberately generous: a molecular
wave function with $B\lesssim0.1\MeV$ has negligible support there, its momentum-space
width being $\sqrt{2\mu B}\approx14\MeV$.

We define the combinatorial fraction, i.e. the fraction of all pairs satisfying both kinematic requirements, as
\begin{equation}
F(a,b;p^{*}_{\max})=\frac{N(a\le\pTp\le b,\;p^{*}\le p^{*}_{\max})}{\Npairs}\,,
  \label{eq:F}
\end{equation}
where
$N_{\rm pairs}=N_{\rm vec}(N_{\rm vec}-1)/2$ is the total number of pairs in the Monte Carlo sample, $a$ and $b$ are the edges of a window in the pair transverse momentum $\pTp$, and $p^{*}_{\max}$ is the upper threshold on $p^{*}$. We consider the sliding windows $[a,a+1]$ shown in Fig.~\ref{fig:F}, the non-overlapping $5\GeV$ bins in Table~\ref{tab:F}, and the wide window $[15,50]$ matching the CMS acceptance, which enters the bound.
The numerator counts the pairs satisfying both kinematic requirements. Thus, $F$ is the fraction of randomly formed pairs that fall within the selected kinematic region. The size of the Monte Carlo sample, $N_{\rm vec}$, is chosen sufficiently large to reduce the statistical uncertainty on F.

This fraction can be used to estimate the number of combinatorial pairs in a Pb--Pb event. For an event containing $N_{\rm cm}$ charm mesons, the total number of possible pairs is $N_{\rm cm}(N_{\rm cm}-1)/2$. The expected number of pairs satisfying the kinematic requirements is therefore
\[
N_{\rm comb}=F\,\frac{N_{\rm cm}(N_{\rm cm}-1)}{2}.
\]
In Sec.~\ref{sec:raa} we obtain $\Ncm\simeq42$ for central Pb--Pb collisions within the acceptance $|y|\leq0.8$, using the measured charm cross section, the number of
binary collisions, nuclear shadowing, and the charm fragmentation fractions.
This holds for pairs whose two mesons are
independent; the few same-vertex pairs in the event, which are correlated, are
treated separately in Sec.~\ref{sec:raa}.

\subsection{Results}
\label{sec:results}

\begin{figure}[t]
  \centering
  \includegraphics[width=\columnwidth]{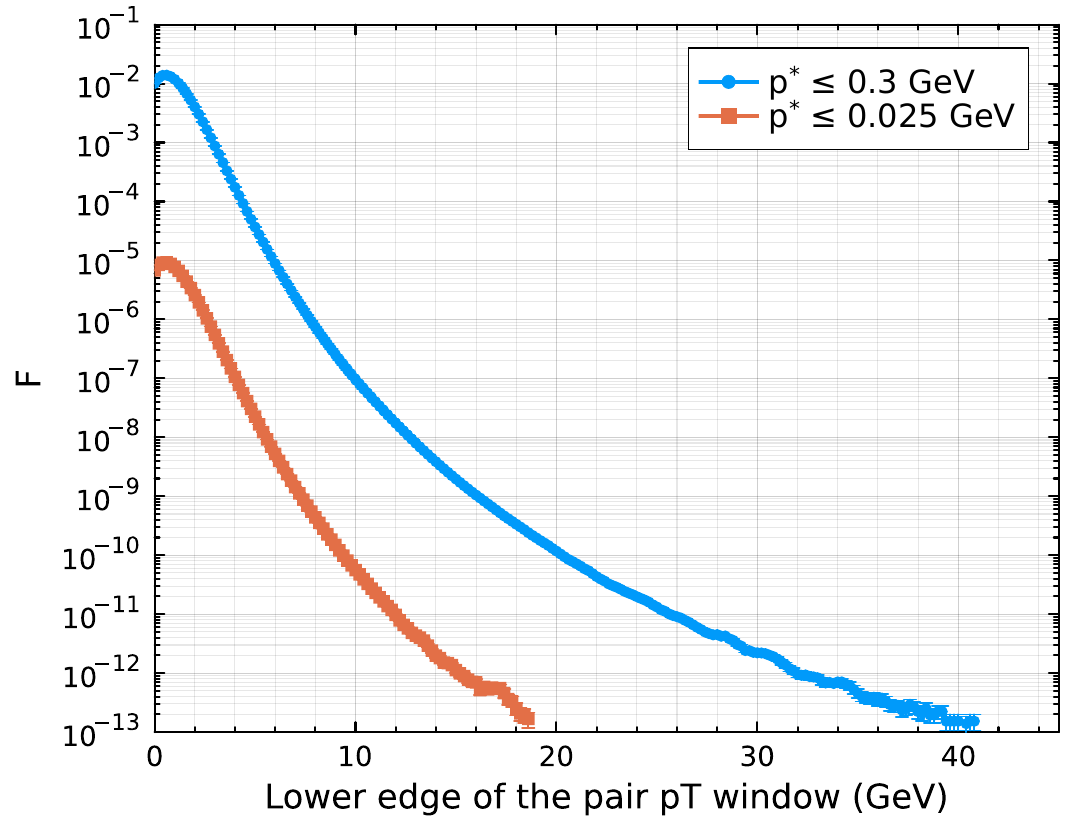}
  \caption{Fraction $F$ of all pairs with $\pTp$ in $[a,a+1]\GeV$ and
  $p^{*}\le p^{*}_{\max}$ versus the lower edge $a$, with Poisson errors (mostly smaller
  than the markers). Windows overlap, so neighboring points are correlated; windows
  with fewer than 10 pairs are not shown.}
  \label{fig:F}
\end{figure}

The Monte Carlo
yields $F$, the probability that two independent
mesons form a pair in a given window of pair transverse momentum $\pTp$ and of $p^{*}$. With $N_{\rm vec}=1.2\times10^{7}$ particles, all $\Npairs=7.2\times10^{13}$
pairs were enumerated exactly. Figure~\ref{fig:F} shows $F$ in
sliding $1\GeV$ windows: it falls by eleven orders of magnitude between
$\pTp\approx1$ and $40\GeV$ for $p^{*}\le0.3\GeV$, and is about three orders lower,
measurable up to $\pTp\approx19\GeV$, for $p^{*}\le25\MeV$.
Table~\ref{tab:F} gives non-overlapping $5\GeV$ bins. In the CMS window,
\begin{align}
  F_{15\text{--}50}&=(4.45\pm0.01)\times10^{-9}   &&(p^{*}\le0.3\GeV),\notag\\
  F_{15\text{--}50}&=(2.83\pm0.20)\times10^{-12}  &&(p^{*}\le25\MeV).
  \label{eq:F1550}
\end{align}

\begin{table*}[t]
\centering
\renewcommand{\arraystretch}{1.25}
\begin{tabular}{c r c c c @{\hspace{1.5em}} r c c c}
\toprule
 & \multicolumn{4}{c}{$p^{*} \le 0.3\GeV$} & \multicolumn{4}{c}{$p^{*} \le 25\MeV$} \\
\cmidrule(lr){2-5} \cmidrule(lr){6-9}
$\pTp$ bin (GeV) & $N$ & $F$ & $\sigma_F$ & $F_{\rm cf}/F$ & $N$ & $F$ & $\sigma_F$ & $F_{\rm cf}/F$ \\
\midrule
$[10,15]$ & 11\,853\,645 & $1.646\e{-7}$  & $4.8\e{-11}$ & 0.999 & 6\,845 & $9.51\e{-11}$ & $1.2\e{-12}$ & 1.001 \\
$[15,20]$ & 296\,666     & $4.120\e{-9}$  & $7.6\e{-12}$ & 0.996 & 196    & $2.72\e{-12}$ & $1.9\e{-13}$ & 0.873 \\
$[20,25]$ & 20\,202      & $2.806\e{-10}$ & $2.0\e{-12}$ & 1.016 & 6$^{\dagger}$ & $8.3\e{-14}$ & $3.4\e{-14}$ & 1.99 \\
$[25,30]$ & 2\,578       & $3.58\e{-11}$  & $7.1\e{-13}$ & 0.990 & 2$^{\dagger}$ & $2.8\e{-14}$ & $2.0\e{-14}$ & 0.73 \\
$[30,35]$ & 463          & $6.43\e{-12}$  & $3.0\e{-13}$ & 0.996 & 0 & $<4.2\e{-14}$\,$^{\ddagger}$ & -- & -- \\
$[35,40]$ & 110          & $1.53\e{-12}$  & $1.5\e{-13}$ & 0.982 & 0 & $<4.2\e{-14}$\,$^{\ddagger}$ & -- & -- \\
\bottomrule
\end{tabular}
\caption{$F$, Eq.~\eqref{eq:F}, in non-overlapping bins, out of
$\Npairs=7.2\times10^{13}$ pairs, with Poisson errors, and its ratio to
$F_{\rm cf}$, the closed-form expression for $F$ derived in
Sec.~\ref{sec:analytic}. $^{\dagger}$Fewer than 10
pairs: relative error above $30\%$. $^{\ddagger}$No pair: $95\%$~C.L. limit
$3/\Npairs$.}
\label{tab:F}
\end{table*}
These two numbers are the main output of the Monte Carlo. They are the probabilities
that an independent pair lands in the CMS window and near threshold, and
Sec.~\ref{sec:raa} multiplies them by the number of pairs in an event, $\Ncm(\Ncm-1)/2$,
to bound the combinatorial contribution to $R_{AA}(X)$.
\subsection{Closed form for \texorpdfstring{$F$}{F}}
\label{sec:analytic}

The Monte Carlo result can be obtained analytically. This both validates the
enumeration and removes its statistical limitation at large $\pTp$. For $p^{*}_{\max}\ll m$ and
two nearly collinear mesons,
\begin{equation}
  F_{\rm cf}(a,b;p^{*}_{\max})=\frac{32\pi}{3}\frac{p^{*3}_{\max}}{m}\,
  \frac{1}{2\pi\,\Delta y}\int_{a/2}^{b/2}\!\frac{\hat f(\pT)^{2}}{\pT}\,d\pT,
  \label{eq:analytic}
\end{equation}
where $\hat f$ is Eq.~\eqref{eq:levy} normalized to unity in $0\le\pT\le40\GeV$,
$\Delta y=1.6$ is the width of the rapidity interval, $p^{*}_{\max}$ is the upper limit on
$p^{*}$ that defines a pair as near threshold, and $m=1.9\GeV$
is the common charm-meson mass used in the generation.
The limits follow from $\pTp\simeq2\pT$: the two mesons have nearly equal momenta, so
the pair carries twice the transverse momentum of either one, and $a\le\pTp\le b$
requires $a/2\le\pT\le b/2$. The details of the derivation of this equation can be found in Appendix~\ref{apanalytic}.

An estimation of the parameter systematic uncertainties can be done using Eq.~\eqref{eq:analytic}, by varying $T$ and $n$ independently over the
one-standard-deviation ranges quoted in Appendix~\ref{app:code}. This results in $F_{{\rm ct},15\text{--}50}$
between $0.31$ and $2.83$ times its central value. Since $T_q$ and $q$ are
correlated in the fit of Ref.~\cite{Su:2021tsallis}, the independent variation
overestimates the spread; the correlated combinations give $0.78$--$1.27$. A factor
$\sim3$ is therefore a conservative systematic on $F$, negligible against the two
orders of magnitude or more that separate the combinatorial contribution from the
measured $R_{AA}(X)$, as Sec.~\ref{sec:raa} shows.

\section{The bound on \texorpdfstring{$R_{AA}(X)$}{RAA(X)}}
\label{sec:raa}

In this Section we will write $R_{AA}(X)$ as the sum of a same-vertex and a cross-vertex term, bound each,
and predict its value to be compared with the measurement.

\subsection{Decomposition}
\label{sub:decomp}

All yields are mean numbers per event in the window $15\le\pTp\le50\GeV$ at
midrapidity, in the collision system $S=pp$ or Pb--Pb. We write $N_h^{S}$ for the number
of objects $h$ per event and
$R_{AA}(h)\equiv N_h^{\rm PbPb}/(\Ncoll N_h^{pp})$ for its nuclear modification factor,
with $h=X$, $D^{0}$, $\psi(2S)$ or a same-vertex $\DDs$ pair. Here $\Ncoll$ is the mean
number of binary nucleon--nucleon collisions of the centrality class, computed in the
Glauber model at $5.02$~TeV~\cite{ALICE:glauber}: $\langle\Ncoll\rangle\simeq425$ in
the $0$--$90\%$ class of the CMS $X(3872)$ measurement and $\langle\Ncoll\rangle\simeq1572$ in the
$0$--$10\%$ most central collisions. $N_{\rm thr}^{S}$ is the number of near-threshold
$\DDs$ pairs, i.e.\ with $p^{*}\le p^{*}_{\max}$ (Sec.~\ref{sec:formation}), and $\Ncm$ the number of
charm mesons in one Pb--Pb event within $|y|\le0.8$, introduced in Sec.~\ref{sec:MC}.
It is not measured, and Sec.~\ref{sub:comb} estimates it from the charm cross section.

By Sec.~\ref{sec:formation} a near-threshold pair becomes an $X(3872)$ with the same
probability $P$ in both systems,
\begin{equation}
  N_X^{S}=P\,N_{\rm thr}^{S}\,.
  \label{eq:NXpp}
\end{equation}
In Pb--Pb, the near-threshold pairs are of two kinds, those whose mesons come from the
same hard vertex, as in $pp$, and those whose mesons come from different vertices:
\begin{equation}
  N_{\rm thr}^{\rm PbPb}=\Ncoll\,R_{AA}^{\rm pair}\,N_{\rm thr}^{pp}+N^{\rm comb}\,.
  \label{eq:NthrAA}
\end{equation}
The first term would be $\Ncoll N_{\rm thr}^{pp}$ if a Pb--Pb event were a
superposition of $\Ncoll$ independent nucleon--nucleon collisions, and
Eq.~\eqref{eq:NthrAA} defines $R_{AA}^{\rm pair}$ as the deviation from that.
It depends on what the medium does to a $c\bar c$ pair: no measurement fixes it, and
Sec.~\ref{sub:pair} bounds it. The second term is what the Monte Carlo counts.

An event with $\Ncm$ charm mesons contains $\Ncm(\Ncm-1)/2$ meson pairs of all kinds.
Among them are the same-vertex pairs, already counted in the first term of
Eq.~\eqref{eq:NthrAA}: each hard vertex produces one $c$ and one $\bar c$, hence at most
one meson pair, and there are $N_S\leq\Ncm/2$ of them. Since our goal is to derive an upper bound, we neglect this negative contribution to the cross-vertex pairs number 
\begin{equation}
  N_{\rm cross}=\frac{\Ncm(\Ncm-1)}{2}-N_S\leq\frac{\Ncm(\Ncm-1)}{2}\,.
  \label{eq:crosspairs}
\end{equation}
The two mesons of a cross-vertex pair are uncorrelated, which is exactly the situation
sampled by the Monte Carlo: a fraction $F_{15\text{--}50}$, Eq.~\eqref{eq:F1550}, of
them lies in the window and near threshold. Including the flavor content of the pair,
\begin{equation}
  N^{\rm comb}\leq\varepsilon\,F_{15\text{--}50}\,\frac{\Ncm(\Ncm-1)}{2}
  \label{eq:Ncomb}
\end{equation}
with $\varepsilon=\tfrac12\times2x_Dx_{D^{*}}\approx0.15$, where $x_D=f_D/f_m=0.61$ and
$x_{D^{*}}=f_{D^{*}}/f_m=0.24$ are the fractions of charm mesons that are a $D^{0}$ and
a $D^{*0}$, Eq.~\eqref{eq:fragfrac}. The factor $\varepsilon$ is the fraction of
cross-vertex meson pairs with the $\DDs$ content: the two mesons come from independent
vertices, so half of the pairs are $c\bar c$ rather than $cc$ or $\bar c\bar c$, and of
these a fraction $2x_Dx_{D^{*}}$ has one $D$ and one $D^{*}$. \footnote{Since $f_D$ includes the $D^{*0}\to D^0$ decays, $x_D$ overestimates the number of
$D^0$ mesons, which makes $\varepsilon$ conservative. Without the feed-down, we would
have $f_D\approx0.131$ and $x_D=0.20$, hence $\varepsilon\approx0.05$, three times smaller
than the value we use. The bound on $\Delta R_{AA}^{\rm comb}$ derived below, which is
proportional to $\varepsilon$, is therefore a conservative upper bound.}

The nuclear modification factor of the $X(3872)$ is its Pb--Pb yield divided by $\Ncoll$ times
its $pp$ yield. Inserting Eq.~\eqref{eq:NXpp} for both systems, then
Eq.~\eqref{eq:NthrAA}, $P$ cancels and
\begin{align}
  R_{AA}(X)&\equiv\frac{N_X^{\rm PbPb}}{\Ncoll N_X^{pp}}
  =R_{AA}^{\rm pair}+\Delta R_{AA}^{\rm comb},
  \label{eq:RAAX}\\
  \Delta R_{AA}^{\rm comb}&\equiv\frac{N^{\rm comb}}{\Ncoll\,N_{\rm thr}^{pp}}\,.
  \label{eq:dRdef}
\end{align}

\subsection{The cross-vertex term}
\label{sub:comb}

$N_{\rm thr}^{pp}$ is not measured. But $P\le1$ in Eq.~\eqref{eq:NXpp} gives
$N_{\rm thr}^{pp}\ge N_X^{pp}$, so that Eq.~\eqref{eq:dRdef} implies
\begin{equation}
  \Delta R_{AA}^{\rm comb}\le\frac{N^{\rm comb}}{\Ncoll\,N_X^{pp}}
  \label{eq:bound}
\end{equation}
with a denominator fixed by data.

The denominator needs the $pp$ yield $N_X^{pp}$. The number of $X$ per $D^{0}$ in $pp$ is
Eq.~\eqref{eq:XoverD0}, so that
\begin{equation}
  N_X^{pp}=\frac{N_X^{pp}}{N_{D^{0}}^{pp}}\,N_{D^{0}}^{pp}=3.5\times10^{-3}\,N_{D^{0}}^{pp}\,.
  \label{eq:NXppchain}
\end{equation}
The number of $D^{0}$ per inelastic event is the ratio of two cross sections: that
for producing a $D^{0}$ in the window, $\sigma(D^{0},\pT>15\GeV,|y|<1)$, divided by
the total inelastic $pp$ cross section, $\sigma_{\rm inel}=67.6$~mb at
$5.02$~TeV~\cite{ALICE:glauber}.
The former is the integral of the prompt
$(D^{0}+\bar D^{0})/2$ spectrum measured by CMS at $5.02$~TeV~\cite{CMS:D0pp5} over
$\pT>15\GeV$, $|y|<1$, $\sigma(D^{0})=0.79\ \mu{\rm b}$. Thus
\begin{equation}
  N_{D^{0}}^{pp}=\frac{\sigma(D^{0})}{\sigma_{\rm inel}}
  =\frac{0.79\times10^{-3}\,{\rm mb}}{67.6\,{\rm mb}}
  =1.2\times10^{-5}
  \label{eq:Npp}
\end{equation}
and Eq.~\eqref{eq:NXppchain} gives $N_X^{pp}=4.2\times10^{-8}$ in $|y|<1$, i.e. $N_X^{pp}=0.8\times4.2\times10^{-8}=3.4\times10^{-8}$ in the interval $|y|\le0.8$ of $\Ncm$ and $F_{15\text{--}50}$. The same number can be estimated from the $c\bar c$ cross
section per unit rapidity measured by ALICE at midrapidity in $pp$ collisions at
$5.02$~TeV~\cite{ALICE:charmxsec},
\begin{equation}
  \frac{d\sigma_{c\bar c}}{dy}\bigg|_{|y|<0.5}=1.17\pm0.04\,({\rm stat})
  ^{+0.13}_{-0.10}\,({\rm syst})\ {\rm mb}.
  \label{eq:dsigdy}
\end{equation}
Taking it flat over $|y|<1$, $\sigma_{c\bar c}=2\times1.17=2.34$~mb; a fraction
$f_D=0.391$ of charm quarks hadronize to $D^{0}$, Eq.~\eqref{eq:fragfrac}, and a
fraction $\Phi=8.1\times10^{-4}$ of those lies above $15\GeV$, Eq.~\eqref{eq:Phi},
so that $f_D\,\sigma_{c\bar c}\,\Phi\simeq0.74\ \mu{\rm b}$, within $10\%$ of the
measured value, which is the one used.

The numerator needs the charm multiplicity $\Ncm$. A superposition of $\Ncoll$ nucleon--nucleon
collisions would give, per unit rapidity, $\Ncoll$ times the number of $c\bar c$
pairs per inelastic $pp$ event, $(d\sigma_{c\bar c}/dy)/\sigma_{\rm inel}$ with the
cross sections of Eq.~\eqref{eq:dsigdy} and below it. Nuclear shadowing lowers
this by a factor $R_{\rm shad}\simeq0.75$.\footnote{\label{fn:shadow}
At small
momentum fraction $x$ --- for charm at midrapidity at the LHC,
$x\sim2m_c/\sqrt{s_{NN}}\sim10^{-3}$ --- the gluon density per nucleon in lead is lower
than in a free proton, by a factor $R_g^{\rm Pb}(x,\mu^{2})=g_{\rm Pb}/g_{p}$. We call
$R_{\rm shad}$ the reduction factor of the charm yield: the number of $c\bar c$ pairs
produced in a Pb--Pb event divided by $\Ncoll$ times the number produced in a $pp$
event, before any interaction with the medium. Since charm is produced mostly by gluon
fusion, $gg\to c\bar c$, and in a Pb--Pb collision both gluons come from bound
nucleons, $R_{\rm shad}\simeq R_g^{\rm Pb}(x_1)\,R_g^{\rm Pb}(x_2)\simeq
[R_g^{\rm Pb}(x)]^{2}$ at midrapidity. At $x\simeq10^{-3}$ and $\mu=2m_c$ the global
fits of nuclear parton densities give $R_g^{\rm Pb}=0.69^{+0.12}_{-0.24}$
(EPPS21~\cite{EPPS21}) and $0.65^{+0.23}_{-0.13}$ (nCTEQ15~\cite{nCTEQ15}), at $90\%$
confidence level, which is the strongest shadowing, at $p_T\simeq0$. At the larger $p_T$ relevant here, the analytical shadowing, calculated in the $p_T$ range of interest according to \cite{Escobedo:2021ifp}, is $R_{\rm shad}\simeq 0.7$ in the most central events and $R_{\rm shad}\simeq 0.75$ in the $0$--$90\%$ class, which we use throughout.}
\begin{align}
  \frac{dN_{c\bar c}}{dy}&=\Ncoll\,\frac{d\sigma_{c\bar c}/dy}{\sigma_{\rm inel}}\,
  R_{\rm shad}\notag\\
  &=1572\times\frac{1.17\ {\rm mb}}{67.6\ {\rm mb}}\times0.75
  =20.4
  \label{eq:dNccdy}
\end{align}
for the $0$--$10\%$ most central collisions. Over $|y|\le0.8$, an interval of
width $1.6$, this gives $33$ $c\bar c$ pairs,
i.e.\ $66$ charm quarks; with a fraction $f_m\approx0.64$ of them hadronizing
into mesons, Eq.~\eqref{eq:fragfrac},
\begin{equation}
  \Ncm\simeq42.
  \label{eq:Nc}
\end{equation}

We can now evaluate the bound. The CMS measurement is in the $0$--$90\%$ class, over which $\Ncoll$,
and with it $\Ncm$, varies from event to event; the cross-vertex term is then
$\langle N^{\rm comb}\rangle/(\langle\Ncoll\rangle N_{\rm thr}^{pp})$, with averages
over the class. We take $\Ncm$ from Eq.~\eqref{eq:Nc} rescaled to
each $\Ncoll$, $\Ncm=0.027\,\Ncoll$, and average over the $\Ncoll$ distribution of
Ref.~\cite{ALICE:glauber}, with $\langle\Ncoll\rangle=425$ and
$\langle\Ncoll^{2}\rangle=4.5\times10^{5}$: $\langle\Ncm(\Ncm-1)/2\rangle=158$. With
$\varepsilon=0.15$ and $F_{15\text{--}50}$ from Eq.~\eqref{eq:F1550},
Eq.~\eqref{eq:Ncomb} gives $\langle N^{\rm comb}\rangle\leq1.1\times10^{-7}$
($p^{*}\le0.3\GeV$) and $6.7\times10^{-11}$ ($p^{*}\le25\MeV$); with
$\langle\Ncoll\rangle N_X^{pp}=425\times3.4\times10^{-8}=1.4\times10^{-5}$ from
Eqs.~\eqref{eq:NXppchain}--\eqref{eq:Npp}, Eq.~\eqref{eq:bound} gives, for the
$0$--$90\%$ class,
\begin{equation}
  \Delta R_{AA}^{\rm comb}\le
  \begin{cases}
    7.3\times10^{-3} & (p^{*}\le0.3\GeV),\\
    4.7\times10^{-6} & (p^{*}\le25\MeV).
  \end{cases}
  \label{eq:final}
\end{equation}
Each input was chosen to make this large ($P=1$ and $R_{\rm shad}=0.75$ of the $0-90\%$ class also in the most central collisions, where it is 0.7); the result survives the $\approx50\%$
uncertainty on $N_X^{pp}/N_{D^{0}}^{pp}$ and the factor $\sim3$ on $F$
(Sec.~\ref{sec:analytic}): even with both at their limits, it stays an order of magnitude
below $R_{AA}(D^{0})\ge0.35$ and almost two below the $R_{AA}(X)\approx 1.5$ that present data suggest.
The latter also covers the
use of the $0$--$10\%$ spectral shape in $F$: in the $0$--$90\%$ class the $D^{0}$
spectrum at $7$--$25\GeV$ is harder, by the ratio $\simeq1.4$ of the two
$R_{AA}(D^{0})$~\cite{CMS:D0pp5}, which raises $F\propto\hat f^{2}$ by about a
factor $2$. Since
$\Ncm^{2}\propto\Ncoll^{2}$, $\Delta R_{AA}^{\rm comb}\propto\Ncoll$ grows with
centrality: in the $0$--$10\%$ most central collisions, with $\Ncm=42$, so that
$\Ncm(\Ncm-1)/2=861$ and $N^{\rm comb}\leq5.7\times10^{-7}$ and $3.7\times10^{-10}$, it is bounded by $1.1\times10^{-2}$ and $6.8\times10^{-6}$.

The bound also places a requirement on $pp$ collisions. It rests on
$N_{\rm thr}^{pp}\ge N_X^{pp}$: a molecule cannot be produced without a
near-threshold pair to form it. This becomes a requirement on charm correlations
once the near-threshold pairs are counted as a fraction of all pairs. Let
$N_{\DDs}^{pp}$ be the number of same-vertex $\DDs$ pairs per $pp$ event in the
window, whatever their relative momentum, and $p^{pp}$ the fraction of them with
$p^{*}\le p^{*}_{\max}$, so that $N_{\rm thr}^{pp}=p^{pp}N_{\DDs}^{pp}$. Dividing
$N_{\rm thr}^{pp}\ge N_X^{pp}$ by $N_{\DDs}^{pp}$, and using the definition of
$R^{pp}$, Eq.~\eqref{eq:rppdef},
\begin{equation}
  p^{pp}\ge\frac{N_X^{pp}}{N_{\DDs}^{pp}}=R^{pp}\approx1.1\times10^{-2}
  \label{eq:pmin}
\end{equation}
by Eq.~\eqref{eq:rpp}. A molecular $X(3872)$ therefore requires that in vacuum at least
one same-vertex $\DDs$ pair in $90$ be near threshold. For comparison, among
\emph{uncorrelated} pairs in the window the near-threshold fraction is
$F_{15\text{--}50}/F^{\rm all}_{15\text{--}50}=4.45\times10^{-9}/3.6\times10^{-4}
\approx10^{-5}$ for $p^{*}\le0.3\GeV$, where $F^{\rm all}_{15\text{--}50}=3.6\times10^{-4}$
is the fraction of all pairs in the window, counted in the same Monte Carlo sample
without the $p^{*}$ cut.

Whether vacuum collisions supply that many near-threshold
pairs was examined in Ref.~\cite{Bignamini:2009sk} for the Tevatron, with
\textsc{Herwig} and \textsc{Pythia} tuned to the CDF $D^{0}D^{*-}$ azimuthal
correlations, for $\pT>5\GeV$ and $|y|<0.6$. The comparison is between two cross
sections. The $X(3872)$ one: CDF measures $\sigma(X)\,\Bx\simeq3.1$~nb, so that with
$\Bx=4.3\%$
\begin{equation}
  \sigma(X)\simeq\frac{3.1\ {\rm nb}}{0.043}\simeq72\ {\rm nb}.
  \label{eq:sigXcdf}
\end{equation}
The pair one: the Monte Carlo gives $\sigma_{\rm thr}(\DDs)\simeq0.07$--$0.11$~nb
for $p^{*}\le35\MeV$, close to our tight window, and a $2.2$ nb for $p^{*}\le0.3\GeV$.
Dividing both by $\sigma_{\rm inel}$ turns them into yields per event, and their
ratio is
\begin{equation}
  \frac{N_{\rm thr}^{p\bar p}}{N_X^{p\bar p}}=\frac{\sigma_{\rm thr}(\DDs)}{\sigma(X)}
  \simeq
  \begin{cases}
    3\times10^{-2} & (p^{*}\le0.3\GeV),\\[2pt]
    10^{-3} & (p^{*}\le0.035\GeV).
  \end{cases}
  \label{eq:MCthr}
\end{equation}
The requirement $N_{\rm thr}\ge N_X$ is violated by one to three orders of
magnitude. In the language of Eq.~\eqref{eq:pmin}, and taking $R\approx1.1\times10^{-2}$
for the Tevatron kinematics as well, the Monte Carlo gives
$p^{p\bar p}=(N_{\rm thr}/N_X)\,R\approx3\times10^{-4}$ and $10^{-5}$, against
the $1.1\times10^{-2}$ required. This is the conclusion of Ref.~\cite{Bignamini:2009sk}: a
molecular $X(3872)$ cannot be produced at the observed rate. Larger relative momenta, of
the order of the pion mass, were argued to contribute through rescattering on
comoving pions~\cite{Artoisenet:2009wk}; they are taken into account by our generous effective value
$p^{*}\le0.3\GeV$, which fails by a factor $\sim30$ all the same.

For the present paper the consequence is a simple alternative. Either the molecular
picture is consistent in $pp$, Eq.~\eqref{eq:pmin} holds, and Eq.~\eqref{eq:final}
follows as derived; or it is not, and the $X(3872)$ is not a molecule before any Pb--Pb
argument is made. The bound~\eqref{eq:final} is to be read under the first horn.

\subsection{The same-vertex term}
\label{sub:pair}

When the $X(3872)$ is formed from a $\DDs$ pair whose two mesons come
from the same $c\bar c$ pair, the molecule itself does not feel the medium: it forms in
vacuum, after the fireball has disappeared (Sec.~\ref{sec:formation}). The $c\bar c$
pair it comes from, however, is produced at the beginning of the collision and crosses
the quark--gluon plasma, interacting with it before hadronizing. The $X(3872)$ inherits this modification through the number of near-threshold mesons pairs available to form it. In this subsection we bound this effect.

The quantity to bound is $R_{AA}^{\rm pair}$, defined by
Eq.~\eqref{eq:NthrAA}. Let $N_{\rm thr,sv}^{S}$ be the number of near-threshold
pairs whose two mesons come from the same vertex. In Pb--Pb it is all
near-threshold pairs minus the cross-vertex ones, $N_{\rm thr}^{\rm PbPb}-N^{\rm comb}$;
in $pp$, where there are no cross-vertex pairs, it is all of them,
$N_{\rm thr}^{pp}$. The factor in Equation~\eqref{eq:NthrAA} then reads
\begin{equation}
  R_{AA}^{\rm pair}=\frac{N_{\rm thr}^{\rm PbPb}-N^{\rm comb}}{\Ncoll\,N_{\rm thr}^{pp}}
  =\frac{N_{\rm thr,sv}^{\rm PbPb}}{\Ncoll\,N_{\rm thr,sv}^{pp}}\,.
  \label{eq:Rpairdef}
\end{equation}
The cross-vertex pairs $N^{\rm comb}$, bounded in Sec.~\ref{sub:comb}, are thereby
removed: everything that follows concerns same-vertex pairs only.
The measured single-meson spectra do not fix it: two
media with identical $D$-meson spectra may differ arbitrarily in the correlation
between the two mesons of a pair, and it is the correlation that decides how many
pairs are near threshold. We show instead that
\begin{equation}
  R_{AA}^{\rm pair}\lesssim R_{AA}(D^{0})\big|_{\pT=\pTp}\,,
  \label{eq:pairaim}
\end{equation}
the nuclear modification factor of a single $D$ meson at the pair transverse
momentum, which is measured. The argument has one idea: a same-vertex pair
contributes to $N_{\rm thr}$ only if it satisfies two conditions, and the
medium can only make each of them harder to satisfy.
The pair must (i) lie in the window,
$15\le\pTp\le50\GeV$, and (ii) be near threshold, $p^{*}\le p^{*}_{\max}$. Let
$N_{\DDs}^{S}$ be the number of same-vertex $\DDs$ pairs per event satisfying (i),
whatever their $p^{*}$, and let $p^{S}$ be the fraction of those pairs that also satisfy
(ii), as already introduced for $pp$ in Eq.~\eqref{eq:pmin} --- equivalently, $p^S$ is the probability that a given pair in the window is near
threshold. The number of same-vertex pairs satisfying both conditions is then the
number in the window times that fraction,
\begin{equation}
  N_{\rm thr,sv}^{S}=N_{\DDs}^{S}\;p^{S}.
  \label{eq:twocond}
\end{equation}
Inserting Eq.~\eqref{eq:twocond}, for $S={\rm PbPb}$ in the numerator and $S=pp$ in
the denominator, into the last form of Eq.~\eqref{eq:Rpairdef},
\begin{equation}
  R_{AA}^{\rm pair}=\frac{N_{\DDs}^{\rm PbPb}}{\Ncoll\,N_{\DDs}^{pp}}\times
  \frac{p^{\rm PbPb}}{p^{pp}}
  \equiv R_{AA}(\DDs)\times\frac{p^{\rm PbPb}}{p^{pp}}\,.
  \label{eq:split}
\end{equation}
The first factor asks whether the medium changes the number of pairs in the window;
the second, whether it changes the fraction of them that are near threshold. We
bound each in turn.

Take condition (i) first, the pair lies in the window. The medium can only remove
pairs from it. 
Two effects act on
the number of $c\bar c$ pairs above a fixed $\pTp$, and both lower it: shadowing
(footnote~\ref{fn:shadow})
reduces the number of pairs produced, and energy loss shifts pairs below the cut.
Neither can add pairs, so $R_{AA}(\DDs)\le1$. How far below one depends on how a
near-threshold pair, whose two mesons are collinear and share $\pTp$ about equally,
loses energy in the medium.

In Appendix~\ref{app:eloss} we discuss the effect of energy loss, reaching the conclusion that
\begin{equation}
  R_{AA}(\DDs)\lesssim R_{AA}(D^{0})\big|_{\pT=\pTp}\,.
  \label{eq:RDDs}
\end{equation}
In the $0$--$100\%$ centrality class measured by CMS~\cite{CMS:D0pp5}, the closest
published to the $0$--$90\%$ of the $X(3872)$ measurement, $R_{AA}(D^{0})=0.35$,
$0.46$, $0.51$, $0.61$ and $0.76$ for $\pT=15$--$20$, $20$--$25$, $25$--$30$,
$30$--$40$ and $40$--$60\GeV$. Weighted with the $pp$ spectrum, which is dominated
by the $15$--$25\GeV$ region, it is $\approx0.4$ over the window, and Eq.~\eqref{eq:RDDs} gives
$R_{AA}(\DDs)\lesssim0.4$. Case (b) of Appendix~\ref{app:eloss}  alone, with $R_{AA}(D^{0})\approx0.26$--$0.31$ at
$\pT=\pTp/2$, would give $\approx0.08$, a bound five times tighter.

Turn now to condition (ii), that the pair is near threshold. Let $w^{S}(\bm p^{*})$ be the
probability density of the momentum $\bm p^{*}$ of the $D$ in the rest frame of the
same-vertex pairs in the window, $\int w^{S}\,d^{3}p^{*}=1$, and let $B$ be the ball
$|\bm p^{*}|\le p^{*}_{\max}$, so that
\begin{equation}
  p^{S}=\int_{B}w^{S}(\bm p^{*})\,d^{3}p^{*}
  \label{eq:Prho}
\end{equation}
The question is whether the medium can raise the probability content of a small ball
centered at threshold. We show in Appendix~\ref{app:ball} that it can only lower it, because the medium flattens
the peak at threshold, yielding $p^{\rm PbPb}\le p^{pp}$~\eqref{eq:smear}.

Combining the two conditions, Eqs.~\eqref{eq:RDDs} and~\eqref{eq:smear} in
Eq.~\eqref{eq:split} give
\begin{equation}
  R_{AA}^{\rm pair}=R_{AA}(\DDs)\times\frac{p^{\rm PbPb}}{p^{pp}}
  \lesssim R_{AA}(D^{0})\big|_{\pT=\pTp}
  ,
  \label{eq:pairbound}
\end{equation}
which is Eq.~\eqref{eq:pairaim}. The two assumptions are the ordering of energy losses
in condition (i) and the shape of $w^{pp}$ in condition (ii).

\subsection{Main result}
\label{sub:main}

By Eq.~\eqref{eq:RAAX}, $R_{AA}(X)=R_{AA}^{\rm pair}+\Delta R_{AA}^{\rm comb}$. The
same-vertex term is bounded by Eq.~\eqref{eq:pairbound}, and the cross-vertex term by
Eq.~\eqref{eq:final}, so that
\begin{equation}
  R_{AA}(X)\lesssim R_{AA}(D^{0})+7.3\times10^{-3}
  \label{eq:RAAbound}
\end{equation}
with $R_{AA}(D^{0})$ taken at $\pT=\pTp$, which is also the transverse momentum of the
$X(3872)$ formed from the pair. Since $R_{AA}(D^{0})\ge0.35$, the second term is at most about
$2\%$ of the first, and
\begin{equation}
  R_{AA}(X)\lesssim R_{AA}(D^{0})\,.
  \label{eq:step3}
\end{equation}
Writing both factors as ratios of yields, $R_{AA}(h)=N_h^{\rm PbPb}/(\Ncoll N_h^{pp})$,
$\Ncoll$ cancels in their ratio and
\begin{equation}
  \frac{N_X^{\rm PbPb}/N_{D^{0}}^{\rm PbPb}}{N_X^{pp}/N_{D^{0}}^{pp}}
  =\frac{R_{AA}(X)}{R_{AA}(D^{0})}\lesssim1,
  \label{eq:main}
\end{equation}
where $N_X^{S}/N_{D^{0}}^{S}$ is the number of $X(3872)$ per $D^{0}$ at the same $\pT$ in the
system $S$. This is the central result of the paper: \emph{a molecular $X(3872)$ is
suppressed in Pb--Pb at least as much as open charm}; equivalently, the number of $X(3872)$
per $D^{0}$ cannot grow from $pp$ to Pb--Pb. With the measured
$R_{AA}(D^{0})\approx0.4$ at the CMS transverse momenta and centrality,
\begin{equation}
  R_{AA}(X)\lesssim0.4\qquad(15\le\pT\le50\GeV).
  \label{eq:RAAnum}
\end{equation}
In the form of Eq.~\eqref{eq:main} the $\psi(2S)$ plays no role, and the energy-loss
estimate~\eqref{eq:RDDs} enters only through the comparison of a pair with a single meson.

\subsection{Results of the simulations with PACIAE}
\label{subsec:paciae}

Simulations performed with the PACIAE model~\cite{Sa:2011ye,Lei:2023srp,Lei:2024kam} together with the DCPC framework~\cite{Yan:2011fq} for coalescence, detailed in Appendix~\ref{sec:paciae}, test the previous conclusions without the simplifying assumptions of
the analytic treatment. The same approach has been used to study the
nuclear modification factor of the (anti)deuteron in
Pb--Pb~\cite{Liu:2022vbg} and to the $X(3872)$ in $pp$ and Pb--Pb~\cite{Xu:2021drf,Xu:2025bpg}. The model reproduces the prompt $D^{0}$ spectra measured by
CMS in $pp$ and Pb--Pb in the range relevant for the pairs. The pairs are
counted in the molecular region $r^{*}<10\fm$, $p^{*}<0.6\GeV$, twice
the loose cut $p^{*}\le0.3\GeV$ of Eq.~\eqref{eq:final}: with the simulated pairs at hand, we take the
widest window motivated in the literature \cite{Artoisenet:2009wk}, which covers the near-threshold region as a
whole with more pairs, and give the results for $p^{*}\le0.3\GeV$ where they are compared
with the analytic bound (Appendix~\ref{sec:dcpc}). In $pp$ the pair cross section in the
molecular region, $4.29\pm0.51$~nb, is compatible
with the estimated prompt $X(3872)$ cross section, Eq.~\eqref{eq:sigX502}, so that the
condition $N_{\rm thr}^{pp}\ge N_X^{pp}$ behind Eq.~\eqref{eq:pmin} is met. Counting the
pairs with the DCPC model, three results stand out:
\begin{enumerate}
\item The combinatorial contribution in the molecular region is
      $0.024\pm0.009$, of the same order as the analytic bound, and below
      $0.04$ at $95\%$~C.L.\ for $p^{*}\le0.3\GeV$, compatible with it at the same relative
      momentum;
      pairs from different vertices dominate only far from threshold, where no
      molecule is formed.
\item At hadronization $R_{AA}(X)=0.73\pm0.18$, but about half of it comes from an excess of
      correlated $c\bar c$ pairs at $r^{*}\lesssim1.5\fm$, where the two mesons
      overlap. The excess is absent in like-sign pairs and does not depend on the
      $pp$ hadronization; it is plausibly due to low-mass $c\bar c$ strings formed in
      the dense partonic system. Without it, and in the wide region, the correlated
      pairs follow $R_{AA}(D^{0})$.
\item After the hadronic cascade the excess has disappeared and
      $R_{AA}(X)=0.13\pm0.08$ ($<0.34$ at $95\%$~C.L.) in the molecular region, for
      every formation time from hadronization to the decoupling of the gas, and
      $0.09\pm0.09$ at $t_{\max}=120\fm/c$, the latest formation time compatible with
      the $X(3872)$ cross section in $pp$. The cascade removes precisely the pairs close in
      space and, as the gas expands, does not replace them.
\end{enumerate}
The simulation predicts a value for $R_{AA}(X)$ below $R_{AA}(D^{0})$, in accordance with
Eq.~\eqref{eq:RAAnum}: a molecular $X$ cannot justify any mechanism for the enhancement
suggested by the data. 

\subsection{Comparison with data}
\label{sub:data}

CMS and ATLAS measure $\rho$, Eq.~\eqref{eq:rhodef}, in both systems \cite{CMS:2021PbPb,ATLAS:2016kwu}. Writing
$N_X^{S}=\rho^{S}\,N_{\psi(2S)}^{S}\,\Bpsi/\Bx$, the branching fractions cancel and
\begin{equation}
  R_{AA}(X)=\frac{\rho^{\rm PbPb}}{\rho^{pp}}\,R_{AA}(\psi(2S))
  \simeq\frac{1.08}{0.10}\times0.14\simeq1.5,
  \label{eq:RAAmeas}
\end{equation}
with $\rho^{pp}\simeq0.10$ from Sec.~\ref{sec:intro} and $R_{AA}(\psi(2S))=0.14\pm0.06$,
the average of the CMS values at $|y|<1.6$ in the $0$--$100\%$ class for
$15<\pT<30\GeV$~\cite{CMS:charmonium}; there is no measurement above $30\GeV$. 

The present significance is limited by the $65\%$ uncertainty of $\rho^{\rm PbPb}$, the $30\%$ uncertainty in $\rho^{pp}$ and the $43\%$ uncertainty of $R_{AA}(\psi(2S))$, which carry
over to Eq.~\eqref{eq:RAAmeas}: $R_{AA}(X)\simeq1.5\pm1.2$. The distance from the bound
$0.4$ is $(1.5-0.4)/1.2\simeq0.9$ standard deviations. The data favor an enhancement but do not
exclude a molecular $X(3872)$.

To see what would settle the question, let the measured value be $R$ with uncertainty
$\sigma$. The bound is excluded at three standard deviations when
$\sigma\le(R-0.4)/3$, i.e.\ $\sigma/R\lesssim25\%$ at the present central value and $20\%$ if it falls to $R\simeq1$. Both require the systematic uncertainty of
$\rho^{\rm PbPb}$, now comparable to the statistical one, to be reduced along with it.
Two choices of observable help. Normalizing the $X(3872)$ to the $D^{0}$ rather than to the
$\psi(2S)$, Eq.~\eqref{eq:main}, removes the $43\%$ uncertainty of
$R_{AA}(\psi(2S))$. And the dependence on centrality is cleaner still: for a molecular
$X(3872)$ the ratio stays at or below one at every $\Ncoll$, since $\Delta R_{AA}^{\rm comb}$
stays below $1.1\times10^{-2}$ even in the most central collisions, so that a rise with
$\Ncoll$ excludes the molecule independently of the overall normalization, whose
systematics largely cancel in a slope.

The comparison has three possible outcomes. The first two apply if the excess is
confirmed, the third if it is not.
\begin{itemize}
\item[(i)] An assumption behind Eq.~\eqref{eq:pairbound} fails:
      either the medium enhances near-threshold charm correlations, or a pair loses
      far less energy than a single $D$ at the same $\pT$. Both are statements about
      $c\bar c$ pairs, testable by a $\DDs$ relative-momentum correlation in Pb--Pb.
\item[(ii)] The molecular premise fails. A compact $X(3872)$ forms in
      $\sim\gamma/\Lambda_{\rm QCD}$, inside the fireball, and $R_{AA}(X)$ becomes a
      survival question like that of the $\psi(2S)$.
\item[(iii)] The excess is a fluctuation. Equation~\eqref{eq:RAAmeas} gives
      $R_{AA}(X)\le0.4$, the bound~\eqref{eq:RAAnum}, for
      $\rho^{\rm PbPb}\le0.4\times0.10/R_{AA}(\psi(2S))$, i.e.\
      $\rho^{\rm PbPb}\le0.29$ at $R_{AA}(\psi(2S))=0.14$.
      This value lies $1.1$ standard deviations below the measured
      $1.08\pm0.71$, Eq.~\eqref{eq:rhodef}: the present data are compatible with
      a molecular $X(3872)$ at that level. In this case the Pb--Pb measurement says
      nothing against the molecule, and Eq.~\eqref{eq:main} is a prediction that a
      more precise measurement will test.
\end{itemize}

\subsection{Limitations}
\label{sub:limits}

The argument rests on the following inputs and assumptions.
\begin{itemize}
\item $N_X^{pp}/N_{D^{0}}^{pp}$, and with it $R^{pp}$, is uncertain by about $50\%$,
      mainly through $\Bx$ and the $\pT$ dependence of $\rho^{pp}$,
      Eq.~\eqref{eq:XoverD0}; $\Ncm$ through $R_{\rm shad}$, Eq.~\eqref{eq:dNccdy}, for
      which the bound uses the value of the $0$--$90\%$ class at all centralities. Both enter only
      $\Delta R_{AA}^{\rm comb}$, which is about $55$ times smaller than
      $R_{AA}(D^{0})$ and more than $200$ times smaller than the measured
      $R_{AA}(X)$.
\item The cross-vertex bound assumes $N_{\rm thr}^{pp}\ge N_X^{pp}$, i.e.\ that the
      molecular picture is consistent in $pp$. Monte Carlo studies at the Tevatron
      find the opposite, Eq.~\eqref{eq:MCthr}. The PACIAE simulation of
      Appendix~\ref{sec:paciae} satisfies it for $p^{*}\le0.6\GeV$ at $r^{*}<10\fm$
      (Sec.~\ref{sec:dcpc-stage3}). If the Tevatron studies are right, the $X(3872)$ is
      not a molecule independently of Pb--Pb.
\item The suppression of a same-vertex pair, Eq.~\eqref{eq:RDDs}, rests on two
      general properties of radiative energy loss (proportionality to the Casimir,
      sub-linear growth with energy), not on a calculation for the pair.
\item The smearing step, Eq.~\eqref{eq:smear}, is exact (Anderson's theorem)
      given a momentum transfer independent of $\bm p^{*}$ and a vacuum density
      $w^{pp}$ symmetric and unimodal about $\bm p^{*}=0$; the latter is supported by
      the PACIAE $pp$ pairs, Appendix~\ref{sec:dcpc-anderson}.
\item At $p^{*}\le25\MeV$ a single elastic rescattering in the hadron gas, which
      transfers $\sim100$--$150\MeV$, removes a pair from the window. This lowers
      $p^{\rm PbPb}$ further and so only strengthens the bound, but it may make the
      tight window unobservable in practice. In PACIAE no Pb--Pb pair is found at
      $p^{*}<50\MeV$ already at hadronization (Appendix~\ref{sec:dcpc}), so the
      survival of so tight a correlation cannot be quantified with the present
      simulation.
\item $R_{AA}(\psi(2S))$ and $R_{AA}(D^{0})$ are taken in the $0$--$100\%$ class, the
      closest published to the $0$--$90\%$ of the $X(3872)$ measurement, and
      $R_{AA}(\psi(2S))$ only up to $30\GeV$.
\end{itemize}

\section{Conclusions}
\label{sec:conclusions}

In this work we have asked what the CMS observation of the $X(3872)$ in Pb--Pb collisions at
$15\le\pT\le50\GeV$ implies if the $X(3872)$ is a loosely bound $\DDs$ molecule, first with
general arguments and then with a full simulation.

At these transverse momenta the molecule forms long after the fireball has
disappeared, Eq.~\eqref{eq:tauhierarchy}, so the comparison between Pb--Pb and $pp$
reduces to counting near-threshold $\DDs$ pairs. Pairs built from charm mesons of
different hard vertices, which a central collision provides in large numbers,
contribute at most $\Delta R_{AA}^{\rm comb}\lesssim7.3\times10^{-3}$ for $p^{*}\le0.3\GeV$
and $4.7\times10^{-6}$ for $p^{*}\le25\MeV$, Eq.~\eqref{eq:final}, as obtained from the exact
enumeration of uncorrelated pairs and from a closed form that reproduces it to $2\%$.
Pairs from a single vertex can only be depleted by the medium, through energy loss and
through the smearing of their relative momentum, Eq.~\eqref{eq:pairbound}. The two
statements together give the central result, Eq.~\eqref{eq:RAAnum}: the number of $X(3872)$
per $D^{0}$ cannot grow from $pp$ to Pb--Pb, and $R_{AA}(X)\lesssim
R_{AA}(D^{0})\approx0.4$. The present data, suggesting $R_{AA}(X)\approx1.5$, exceed this by a
factor $\approx4$, at about one standard deviation.
As an additional argument, results (Sec.~\ref{subsec:paciae}) obtained with PACIAE, a transport model which include partonic and
hadronic evolution, do not support a mechanism for the enhancement
indicated by the data, as long as the $X(3872)$ is consideered a molecule of $D^0\bar{D}^{*0}$ mesons. These findings are summarized in Tab. \ref{tab:summary}.

Experimentally, the question can be decided by a measurement of $R_{AA}(X)$ at the $25\%$ level, best normalized to the $D^{0}$ rather than to the $\psi(2S)$ and binned in centrality: for a molecular $X(3872)$ the ratio of Eq.~\eqref{eq:main} stays at or below one at every centrality. A confirmed enhancement would exclude the molecular interpretation, or require near-threshold $\DDs$ correlations in Pb--Pb, directly
measurable, that neither the analytic bound nor the simulation allows.

\begin{table}[t]
\centering
\renewcommand{\arraystretch}{1.2}
\begin{tabular}{l c c c}
\toprule
 & $p^{*}_{\max}$ (GeV) & $r^{*}_{\max}$ (fm) & $R_{AA}(X)$ \\
\midrule
Semi-analytic, Eq.~\eqref{eq:RAAnum} & $0.3$ & --   & $\lesssim0.4$ \\
PACIAE, stage 4                      & $0.6$ & $10$ & $0.13\pm0.08$ \\
CMS data, Eq.~\eqref{eq:RAAmeas}     & --    & --   & $1.5\pm1.2$ \\
\bottomrule
\end{tabular}
\caption{Summary of $R_{AA}(X)$ in Pb--Pb collisions at $\sqrt{s_{NN}}=5.02$~TeV,
$15\le\pT\le50\GeV$, $0$--$90\%$ centrality. Semi-analytic: upper bound,
Eq.~\eqref{eq:RAAnum}, with $R_{AA}(D^{0})$ in the $0$--$100\%$ class~\cite{CMS:D0pp5}.
PACIAE: after the hadronic cascade (Appendix~\ref{sec:dcpc-stage4}). Data: from the CMS ratio
$X(3872)/\psi(2S)$~\cite{CMS:2021PbPb} and $R_{AA}(\psi(2S))$.}
\label{tab:summary}
\end{table}

\begin{acknowledgments}
NA, EGF, VLP and LRL are supported by European Research Council project ERC-2018-ADG835105 YoctoLHC, by Xunta de Galicia (CIGUS Network of Research Centres), by European Union ERDF, and by the Spanish Research State Agency under projects PID2023152762NB—I00 and CEX2023-001318-M financed by MICIU/AEI/10.13039/501100011033. The work of MAE has been supported by the Maria de Maeztu excellence program under project CEX2024-001451-M, and by project PID2022-136224NB-C21 funded by MICIU/AEI/10.13039/501100011033, and by grant 2021-SGR249 of Generalitat de Catalunya. MAE acknowledges the hospitality of the MITP during the workshop Exotic Quarkonia in Heavy-ion Collisions and the discussions with its participants. VLP has been supported by Xunta de Galicia under project ED481A2022/286.
 AP and ADP acknowledge support under the program ``Progetti di Rilevante Interesse Nazionale'' (PRIN 2022),
published on 2.2.2022 by the Italian Ministry of University
and Research (MUR), Project Title ``The X(3872) files'' --
CUP J53C24002600006 -- Grant Assignment Decree No. 20429
adopted on 6.11.2024 by the Italian Ministry of University and
Research (MUR).
\end{acknowledgments}

\section*{AI use disclosure}
The authors used Claude (Anthropic; models Opus 5.5) to assist in writing the code for the analysis, producing the images, and in revising parts of the text. The authors ran all code themselves and validated the results. All text was reviewed and edited by the authors, who take full responsibility for the content.

\appendix

\section{Numerical calculation of the uncorrelated pairs}
\label{app:code}

This appendix summarizes our parameter choices and the numerical procedures
used to generate the particles and evaluate the pair fractions using our toy Monte Carlo.

 The values of $T$ and $n$ that appear in the $p_T$ distributions of the charm mesons come from the Tsallis--Pareto fits of
Ref.~\cite{Su:2021tsallis} to the ALICE $D$-meson spectra. 
In that work, the spectrum is parametrized in the equivalent form
 $Am_T[1+(q-1)(\mT-m)/T_q]^{-q/(q-1)}$, with a
non-extensivity parameter $q$ and a temperature $T_q$, so that the translation to
Eq.~\eqref{eq:levy} is
\begin{equation}
  n=\frac{q}{q-1},\qquad T=\frac{T_q}{q} \, .
  \label{eq:convention}
\end{equation}
For $D^{0}$ in $0$--$10\%$ Pb--Pb collisions at $5.02$~TeV, that reference gives
$T_q=0.240\pm0.020\GeV$ and $q=1.187\pm0.008$, i.e.\
$T=0.202\pm0.017\GeV$ and $n=6.35\pm0.23$; we use $T=0.20\GeV$ and $n=6.3$.

Ref.~\cite{Su:2021tsallis} also reports a fit to $pp$ collisions, yielding $T=0.43\GeV$ and $n=8$ at
$7$~TeV. The $pp$ Tsallis parameters are nearly energy independent.
These $pp$ parameters are not employed to generate particles in the toy Monte Carlo, but only to calculate the fraction of the $pp$ $D^0$ spectrum above 15 GeV, which is used in Sec.~\ref{sec:raa} to cross-check the measured $pp$ yield.
Defining this fraction as
\begin{equation}
  \Phi(\pT>15\GeV)\equiv
  \frac{\int_{15\GeV}^{\infty}f\,d\pT}{\int_{0}^{\infty}f\,d\pT}
  \label{eq:Phidef}
\end{equation}
and evaluating Eq.~\eqref{eq:levy} with the $pp$ parameters, we obtain
\begin{equation}
  \Phi(\pT>15\GeV)=8.1\times10^{-4} \, .
  \label{eq:Phi}
\end{equation}

The physical masses are $m_{D^{0}}=1.865\GeV$ and
$m_{D^{*0}}=2.007\GeV$, and $m=1.9\GeV$ is a common stand-in for both. Three
remarks justify it. First, $p^{*}$ is obtained in Eq.~\eqref{eq:Q} relative to $2m$
with the same $m$ used in the generation, so it remains exactly the momentum of
either particle in the pair rest frame and no spurious threshold shift is
introduced. Second, for a physical unequal-mass pair the relative momentum is
\begin{equation}
  p^{*}=\frac{\lambda^{1/2}(s,m_{D}^{2},m_{D^{*}}^{2})}{2\sqrt{s}}\,,
  \label{eq:kstarexact}
\end{equation}
with $\lambda$ the K\"all\'en function; since $p^{*}$ will enter the counting only
through the volume of the near-threshold region, which scales with the reduced mass
of the pair, the induced change is the ratio
$\mu_{\rm phys}/(m/2)=0.965/0.95\simeq1.02$, i.e.\ $2\%$. Third, at $\pT\gg m$ the
$D$ and $D^{*}$ spectra differ by less than the uncertainty on $(T,n)$, so a common
$f(\pT)$ is adequate.

The transverse-momentum distribution in Eq.~\eqref{eq:levy} is sampled
using the inverse-transform method. The cumulative distribution is
tabulated using the trapezoidal rule on a uniform grid with spacing
$\Delta p_{\mathrm T}=0.01\GeV$ and inverted by linear interpolation.

The azimuthal angle is sampled uniformly in $[0,2\pi)$ and the rapidity
uniformly in $|y|\leq0.8$. Particles are generated independently of
one another.

For a sample of $N_{\rm vec}$ particles, all distinct unordered pairs
are enumerated exactly, with indices $i<j$. The total number of pairs is
\begin{equation}
  \Npairs = \frac{N_{\rm vec}(N_{\rm vec}-1)}{2}\, .
\end{equation}
The particle momenta are stored in separate arrays for each component.
The pair loop is distributed among the threads in a round-robin
fashion.

For each pair, the invariant mass squared $s$ and the pair transverse
momentum $\pTp$ are calculated according to Eq.~\eqref{eq:Q}.
The condition $p^{*}\leq p^{*}_{\max}$ is implemented by comparing
$s$ with $4(m^2+p^{*2}_{\max})$, without evaluating the square root.
Only pairs passing the loosest threshold are tested against the
selected $\pTp$ windows.
The production run uses $N_{\rm vec}=1.2\times10^7$ particles,
corresponding to $\Npairs=7.2\times10^{13}$ pairs.

The statistical uncertainty on $F$ is estimated using Poisson counting statistics,
\begin{equation}
  \sigma_F=\frac{\sqrt{N}}{\Npairs},
\end{equation}
where $N$ is the number of pairs passing both kinematic requirements.

If no pairs are counted in a given kinematic window, $F$ cannot be directly determined and an upper limit is quoted instead. Assuming Poisson statistics, the probability of observing zero pairs when the expected number is $\lambda$ is $e^{-\lambda}$. Since $e^{-3}\simeq0.05$, values of $\lambda>3$ are excluded at 95\% confidence level. The corresponding upper limit on the fraction is therefore
\begin{equation}
  F<\frac{3}{\Npairs}
  \qquad (95\%~\text{C.L., no pair counted}).
\end{equation}

One caveat concerns the Poisson estimate of $\sigma_F$. The counted pairs are not strictly independent, since a single high-$\pT$ particle can contribute to several pairs. These pairs can therefore fluctuate together, leading to larger statistical fluctuations than predicted by Poisson statistics. Consequently, $\sigma_F$ may underestimate the true uncertainty. This effect is negligible when many different particles contribute, but can become appreciable at the largest values of $\pTp$, where only a few particles populate the selected window.

\section{Analytic expression for the number of uncorrelated pairs}
\label{apanalytic}

The idea is simple. Because the particles are independent, the number of pairs close
to threshold is the number of particles times the number of neighbors that each one
has in the region $p^{*}\le p^{*}_{\max}$ of momentum space. That region is a prolate ellipsoid
of volume $\tfrac{4\pi}{3}\gamma(2p^{*}_{\max})^{3}$, elongated by the boost factor $\gamma$
along the particle momentum, and the density of neighbors is fixed by the generation
prescription of Sec.~\ref{sec:MC}. 

\medskip
 The derivation
proceeds in four steps: (i) the phase-space density of the generated sample,
(ii) the shape and volume of the near-threshold region, (iii) the pair count that
follows, and (iv) its reduction to a one-dimensional integral. 

\medskip
\emph{(i) Density of the sample}

Let $N$ be the number of particles among which pairs are formed: $N_{\rm vec}$ in
the Monte Carlo of Sec.~\ref{sec:MC}, or the charm-meson multiplicity $\Ncm$ of a
single Pb--Pb collision when the result is applied to a single event. We write the number of
particles per unit momentum-space volume as
\begin{equation}
  n(\bm p)=N\,g(\bm p),\qquad \int\! d^3p\;g(\bm p)=1,
  \label{eq:n}
\end{equation}
with $g$ the normalized single-particle density; $N$ will cancel from $F$, which is
therefore a property of the spectrum alone and not of the sample size.

The form of $g$ is fixed by the generation prescription of Sec.~\ref{sec:MC}: one particle is produced with $\pT$ drawn from $\hat f$, i.e.\
Eq.~\eqref{eq:levy} normalized to unity on $0\le\pT\le40\GeV$, with $\varphi$
uniform on $[0,2\pi)$ and $y$ uniform on $|y|\le0.8$, an interval of width
$\Delta y=2\times0.8=1.6$.
The probability of finding that particle in $d\pT\,d\varphi\,dy$ is thus the product
of the three independent factors:
\begin{equation}
  dP=\hat f(\pT)\,d\pT\;\times\;\frac{d\varphi}{2\pi}\;\times\;\frac{dy}{\Delta y}\,.
  \label{eq:dP}
\end{equation}
Expressing the momentum-space measure in the same
variables,\footnote{In cylindrical coordinates
$d^3p=dp_xdp_ydp_z=\pT\,d\pT\,d\varphi\,dp_z$. At fixed $\pT$ the longitudinal
momentum is $p_z=\mT\sinh y$, so $dp_z=\mT\cosh y\,dy=E\,dy$, which turns the last
factor into $E\,dy$.}
\begin{equation}
  d^3p=\pT\,d\pT\,d\varphi\,E\,dy
  \label{eq:measure}
\end{equation}
and taking the ratio,
\begin{equation}
  g(\bm p)=\frac{dP}{d^3p}=\frac{\hat f(\pT)}{2\pi\,\Delta y\;\pT\,E}\,.
  \label{eq:g}
\end{equation}
The factors $2\pi$ and $\Delta y$ are the volumes of the flat azimuthal and rapidity
distributions, and $\pT E$ is the Jacobian of Eq.~\eqref{eq:measure}.

\medskip
\emph{(ii) The near-threshold region}

The momentum $p^{*}$ is the one of Eq.~\eqref{eq:Q}, $4p^{*2}=s-4m^{2}$ with
$s=(p_1+p_2)^{2}$; since $s=2m^{2}+2(E_1E_2-\bm p_1\!\cdot\!\bm p_2)$, in laboratory
variables
\begin{equation}
  4p^{*2}=2\left(E_1E_2-\bm p_1\!\cdot\!\bm p_2-m^{2}\right).
  \label{eq:Qlab}
\end{equation}
Fix $\bm p_1$ and set $\bm p_2=\bm p_1+\bm\delta$. Using
$E_2=(E_1^{2}+2\bm p_1\!\cdot\!\bm\delta+\delta^{2})^{1/2}$,
\begin{equation}
  E_2=E_1+\frac{\bm p_1\!\cdot\!\bm\delta}{E_1}+\frac{\delta^{2}}{2E_1}
      -\frac{(\bm p_1\!\cdot\!\bm\delta)^{2}}{2E_1^{3}}+O(\delta^{3})
  \label{eq:E2exp}
\end{equation}
so that, with $\bm p_1\!\cdot\!\bm p_2=\bm p_1^{2}+\bm p_1\!\cdot\!\bm\delta$, the
terms of order $\delta^{0}$ and $\delta^{1}$ cancel identically,
and we get
\begin{equation}
  4p^{*2}=\delta^{2}-\frac{(\bm p_1\!\cdot\!\bm\delta)^{2}}{E_1^{2}}\,.
  \label{eq:Qmid}
\end{equation}
We decompose $\bm\delta$ into the components along and across $\bm p_1$:
\begin{equation}
  \bm\delta=\delta_{\parallel}\hat{\bm p}_1+\bm\delta_{\perp},
  \ \ 
  \delta^{2}=\delta_{\parallel}^{2}+\delta_{\perp}^{2},
  \ \ 
  \bm p_1\!\cdot\!\bm\delta=|\bm p_1|\,\delta_{\parallel}\,.
\end{equation}
The subtracted term in Eq.~\eqref{eq:Qmid} involves $\bm\delta$ only through
$\bm p_1\!\cdot\!\bm\delta$ and is therefore blind to $\bm\delta_{\perp}$: it removes
part of $\delta_{\parallel}^{2}$ and leaves $\delta_{\perp}^{2}$ untouched,
\begin{equation}
  4p^{*2}=\delta_{\perp}^{2}
       +\delta_{\parallel}^{2}\left(1-\frac{\bm p_1^{2}}{E_1^{2}}\right).
\end{equation}
Finally $1-\bm p_1^{2}/E_1^{2}=m^{2}/E_1^{2}=1/\gamma_1^{2}$, so
\begin{equation}
  4p^{*2}=\delta_{\perp}^{2}+\frac{\delta_{\parallel}^{2}}{\gamma_1^{2}}
  +O\!\left(\frac{\delta^{3}}{E_1}\right),
  \qquad \gamma_1\equiv\frac{E_1}{m}\,.
  \label{eq:Qexp}
\end{equation}
Therefore, a displacement across $\bm p_1$ costs its full length in $2p^{*}$, one
along $\bm p_1$ only $1/\gamma_1$ of it.

Equation~\eqref{eq:Qexp} is needed for one purpose only: to give the volume of the
region $p^{*}\le p^{*}_{\max}$, which is what the pair count will require. The
decomposition into $\delta_{\parallel}$ and $\delta_{\perp}$ plays no further role.
Setting $p^{*}=p^{*}_{\max}$ in Eq.~\eqref{eq:Qexp} and rearranging,
\begin{equation}
  \frac{\delta_{\perp}^{2}}{(2p^{*}_{\max})^{2}}
  +\frac{\delta_{\parallel}^{2}}{\left(2\gamma_1p^{*}_{\max}\right)^{2}}=1,
  \label{eq:ellipsoid}
\end{equation}
i.e. the equation of a prolate ellipsoid with transverse semi-axis
$2p^{*}_{\max}$ and longitudinal semi-axis $2\gamma_1p^{*}_{\max}$: transverse momenta are
boost invariant, longitudinal ones are stretched by $\gamma_1$. Its volume is
\begin{equation}
  V(\bm p_1)=\frac{4\pi}{3}\,\gamma_1\,(2p^{*}_{\max})^{3}
            =\frac{E_1}{m}\,\frac{32\pi}{3}\,p^{*3}_{\max}\,.
  \label{eq:ball}
\end{equation}
This volume is all that Eq.~\eqref{eq:Qexp} contributes to the closed form: it is the
$V(\bm p_1)$ of the partner count in step (iii), and through it the $p^{*3}_{\max}/m$ of
Eq.~\eqref{eq:analytic}. 
The semi-axes themselves are used once more when we assess the accuracy of the closed
form, to estimate how far the elongated boundary smears the $\pTp$ window.

\medskip
\emph{(iii) Counting the pairs.}

Since $p^{*}_{\max}\ll m$, the ellipsoid is small enough that $n$ may be taken constant
across it, so the number of partners of a particle sitting at $\bm p_1$ is
\begin{equation}
  \Delta N(\bm p_1)=\int_{p^{*}\le p^{*}_{\max}}\!\!\! d^3p_2\;n(\bm p_2)
  \;\simeq\;n(\bm p_1)\,V(\bm p_1),
  \label{eq:partners}
\end{equation}
i.e. the density at its center times the volume -- one
counts neighbors in a small momentum-space cell. Two things are implicit. First,
the particles are uncorrelated, so the expected occupancy of the cell is $n\,V$ with
no correlation factor: this is precisely the combinatorial hypothesis whose
consequences are being bounded. Second, $\Delta N$ is an expectation value and is
proportional to $N$, which is why only the ratio $F$, in which $N$ cancels, is a
property of the spectrum rather than of the sample.

Letting every particle play in turn the role of particle~1, and halving because that
scan counts each pair twice, we get
\begin{eqnarray}
  N_{\rm count}&=&\frac12\int\! d^3p_1\;n(\bm p_1)\,\Delta N(\bm p_1)\notag\\
  &=&\frac{16\pi}{3}\frac{p^{*3}_{\max}}{m}\int\! d^3p_1\;n(\bm p_1)^{2}E_1\,.
  \label{eq:count}
\end{eqnarray}
The two powers of $n$ are therefore one for the particle at $\bm p_1$ and one for
its partner in the ellipsoid around it, both evaluated at $\bm p_1$ by
Eq.~\eqref{eq:partners}, while $E_1/m$ is the volume factor~\eqref{eq:ball} and not
a change of variable. Dividing by $\Npairs\simeq N^{2}/2$ and using
Eq.~\eqref{eq:n},
\begin{equation}
  F_{\rm ct}=\frac{32\pi}{3}\frac{p^{*3}_{\max}}{m}\int\! d^3p\;g(\bm p)^{2}E
  \label{eq:Fg}
\end{equation}
in which $N$ has indeed cancelled.

\medskip
\emph{(iv) Reduction to one dimension}

Inserting Eqs.~\eqref{eq:g} and \eqref{eq:measure} in Eq.~\eqref{eq:Fg}, the energy
disappears
and the azimuth and rapidity integrals give $2\pi\,\Delta y$ against the
$(2\pi\Delta y)^{2}$ of $g^{2}$, yielding Eq.~\eqref{eq:analytic}.
The limits in that equation come from the window of Eq.~\eqref{eq:F}: since
$\pTp=|\bm{p}_{{\rm T}1}+\bm{p}_{{\rm T}2}|=2\pT+O(\delta)$, the two mesons share
the pair momentum equally to leading order in $\bm\delta$, so requiring
$a\le\pTp\le b$ requires $a/2\le\pT\le b/2$ of either one. Explicitly, the window
matching the CMS acceptance is $a=15\GeV$, $b=50\GeV$, so that the
integral runs over $7.5\le p\le25\GeV$; the bins of Table~\ref{tab:F} are
$(a,b)=(10,15),(15,20),\dots,(35,40)\GeV$, the first of them integrated over
$5\le p\le7.5\GeV$; and Fig.~\ref{fig:F} uses $b=a+1$ with $a$ advancing in steps of
$0.2\GeV$, so that each point integrates over an interval of $0.5\GeV$ in $p$.

The analytic expression for the combinatorial fraction,
Eq.~\eqref{eq:analytic}, is evaluated by one-dimensional numerical
quadrature and requires no Monte Carlo sampling.

We note that equation~\eqref{eq:analytic} rests on two approximations: the small-$\bm\delta$ form
of $p^{*2}$, Eq.~\eqref{eq:Qexp}, used for the volume, and $\pTp=2\pT$, used for the
window. Both can be tested by evaluating Eq.~\eqref{eq:Fg} numerically with the
exact $p^{*}$ and the exact $\pTp$.
The first costs $0.2\%$ at $p^{*}_{\max}=25\MeV$ and $4\%$ at $0.3\GeV$. The second is
the weaker, because the near-threshold region is elongated:
$2\gamma_1p^{*}_{\max}\simeq3\GeV$ at $\pT=10\GeV$ for the loose cut, so two collinear
mesons of rather different momenta still pass the $p^{*}$ cut and the window edges are
blurred. That costs $3\%$ in the wide window $[15,50]$ which enters the bound, and up
to $10\%$ in the $1\GeV$ windows of Fig.~\ref{fig:F}. The two errors partly cancel and
the net effect is small: Eq.~\eqref{eq:analytic} reproduces the exact enumeration to
$2\%$ or better in every bin of Table~\ref{tab:F} where the statistics allow the
comparison, over five orders of magnitude in $F$. The rapidity acceptance enters only
through the $1/\Delta y$ dilution, edge effects being negligible.

\section{Energy loss of \texorpdfstring{$c\bar c$}{ccbar} pairs}
\label{app:eloss}
To see which energy loss matters, note that a charm quark radiates gluons in vacuum too:
that radiation builds the parton shower and the fragmentation, and it is the same in
$pp$ and in Pb--Pb, so it cancels in $R_{AA}$. What does not cancel is the additional
radiation induced by the medium.

Here we present a semi-quantitative discussion which, nonetheless, leads to the same conclusions; for further discussions and references, see, e.g.~\cite{Apolinario:2022vzg,Mehtar-Tani:2025rty}. Crossing the plasma, the quark exchanges gluons
with its color charges; each exchange gives a transverse kick that shakes off gluons
which would have remained virtual in vacuum. This is non-abelian bremsstrahlung
induced by multiple scattering~\cite{BDMPS,GLV}, to which a smaller collisional loss
adds. For a parton of color representation $R$ crossing a length $L$ of medium with
transport coefficient $\hat q$ (the mean squared transverse momentum acquired per
unit length), the mean radiated energy is, at high energy~\cite{BDMPS},
\begin{equation}
  \Delta E\simeq\frac{\alpha_s C_R}{4}\,\hat q\,L^{2},
  \label{eq:bdmps}
\end{equation}
with at most a logarithmic dependence on the parton energy in other
regimes~\cite{GLV}. Two properties of this medium-induced loss settle the question:
$\Delta E$ is proportional to the Casimir $C_R$ of the color representation, and it
grows more slowly than linearly with the parton energy, so that
$2\,\Delta E(\pT/2)>\Delta E(\pT)$. Losses of independent emitters add. Compare,
at fixed $\pTp$, three cases.
\begin{itemize}
\item[(0)] \emph{A single charm quark} carrying $\pTp$: color factor $C_F=4/3$. Its
      suppression is the measured $R_{AA}(D^{0})|_{\pT=\pTp}$.
\item[(a)] \emph{Coherent pair:} the $c\bar c$ radiates as one color-octet object
      of momentum $\pTp$, as it does early on after $g\to c\bar c$: color factor
      $C_A=3$, at the same energy as in case (0).
\item[(b)] \emph{Incoherent pair:} $c$ and $\bar c$ radiate independently, each with
      $C_F$ at $\pTp/2$; the losses add, with total color factor $2C_F=8/3$, and
      the pair passes the cut only if both mesons do,
      $R_{AA}(\DDs)\simeq[R_{AA}(D^{0})|_{\pT=\pTp/2}]^{2}$.
\end{itemize}
The color factors are already at the level of probabilities. An emission amplitude
off a quark carries a color generator $T^{a}$, and $\sum_a T^{a}T^{a}=C_F$ is what
enters the emission probability, hence $\Delta E$; no further squaring is needed. For
the pair, the amplitudes for emission off $c$ and off $\bar c$ add, and the color
factor of the probability is
\begin{equation}
  (T_c+T_{\bar c})^{2}=T_c^{2}+T_{\bar c}^{2}+2\,T_c\!\cdot\!T_{\bar c}
  =2C_F+2\,T_c\!\cdot\!T_{\bar c}.
  \label{eq:antenna}
\end{equation}
When the radiated gluon cannot tell whether $c$ or $\bar c$ emitted it --- the
transverse separation of the pair is smaller than the resolution length of the medium,
$1/\sqrt{\hat qL}$ --- the interference term
counts in full and Eq.~\eqref{eq:antenna} is the Casimir of the total color charge,
$C_A=3$ for an octet: this is case (a). When the gluon resolves the two emitters, the
interference term averages out and the probabilities add, $2C_F$: case (b). Which
regime applies depends on whether the medium resolves the pair, the in-medium
antenna problem of Ref.~\cite{MehtarTani:2010ma}. The factor
$[R_{AA}(D^{0})]^{2}$ of case (b), by contrast, is a product of two survival
probabilities, not of color factors.

In both (a) and (b) the pair loses more than the single quark of case (0): in (a)
because $C_A>C_F$ at the same energy, in (b) because $2C_F\,\Delta E(\pTp/2)>
C_F\,\Delta E(\pTp)$. Between (a) and (b) the ordering is not fixed --- the color
factors $3$ and $8/3$ are close --- but it does not matter here: \emph{a same-vertex
pair is suppressed at least as much as a single $D$ meson at the same $\pT$},
whichever way it radiates. Using case (0) as the bound is the conservative choice:
it is the least suppressed of the three, hence gives the weakest bound on
$R_{AA}(X)$, the one most favorable to a molecular $X(3872)$. Thus we arrive at Eq.~\eqref{eq:RDDs}.

\section{In-medium probability of a \texorpdfstring{$D$}{D}-meson pair to be at threshold}
\label{app:ball}
We assume that in vacuum $w^{pp}$ is peaked at threshold, in the following
precise sense: $w^{pp}$ is symmetric, $w^{pp}(-\bm p^{*})=w^{pp}(\bm p^{*})$, and unimodal,
i.e.\ for every $t>0$ the region where $w^{pp}(\bm p^{*})\ge t$ is convex. An isotropic
density decreasing in $|\bm p^{*}|$ is the simplest example; its regions $w^{pp}\ge t$ are
balls centered at $\bm p^{*}=0$. Two features of $c\bar c$ production support the
assumption. Gluon splitting, $g\to c\bar c$, produces collinear pairs and populates
small $p^{*}$. The back-to-back configuration populates large $p^{*}$. It dominates the
inclusive charm rate because it is the leading-order process: in $gg\to c\bar c$ and
$q\bar q\to c\bar c$ the two quarks are the only final-state partons and recoil against
each other, at order $\alpha_s^{2}$, whereas a collinear pair needs an additional hard
parton for the $c\bar c$ system to recoil against, at order $\alpha_s^{3}$. Inside our
window, where the pair must carry $\pTp\ge15\GeV$, the balance shifts: a
back-to-back pair has small $\pTp$ and enters the window only through a large momentum
imbalance between $c$ and $\bar c$, i.e.\ at large $p^{*}$ again. In both cases the
large-$p^{*}$ pairs contribute little to the density near the origin, for a geometric
reason: $w$ is a density per unit volume $d^{3}p^{*}$, and the pairs with
$|\bm p^{*}|\simeq p^{*}_0$ are spread over a spherical shell of area $4\pi p^{*2}_0$. Writing
$dP/dp^{*}$ for the probability per unit $|\bm p^{*}|$, an isotropic $w$ satisfies
\begin{equation}
  w(p^{*}_0)=\frac{1}{4\pi p^{*2}_0}\,\frac{dP}{dp^{*}}\bigg|_{p^{*}=p^{*}_0},
  \label{eq:shell}
\end{equation}
so that even a large $dP/dp^{*}$ at $p^{*}_0$ of several GeV gives a density suppressed by
$1/p^{*2}_0$ with respect to the same number of pairs near the origin.

In the fireball each charm quark receives many small momentum transfers; for the
pair this is a random displacement $\bm y$ of $\bm p^{*}$. Let $k(\bm y)$ be its
probability density. The transfers received by $c$ and by $\bar c$ do not depend on
how close the two quarks are in momentum, so $k$ does not depend on $\bm p^{*}$. It is
normalized, $\int k(\bm y)\,d^{3}y=1$ --- pairs are displaced in $p^{*}$, not destroyed;
pairs pushed out of the window are already counted in condition (i) in Sec.~\ref{sub:pair} --- and no other
property of $k$ is needed. A pair found at $\bm p^{*\prime}$ after the medium entered it at
$\bm p^{*}=\bm p^{*\prime}-\bm y$, so
\begin{equation}
  w^{\rm PbPb}(\bm p^{*\prime})=\int k(\bm y)\,w^{pp}(\bm p^{*\prime}-\bm y)\,d^{3}y.
  \label{eq:conv}
\end{equation}

The bound follows from a theorem of Anderson~\cite{Anderson:1955}: if $w$ is
symmetric and unimodal and $C$ is a convex region symmetric under
$\bm p^{*}\to-\bm p^{*}$, then for every displacement $\bm y$
\begin{equation}
  \int_{C+\bm y}w(\bm p^{*})\,d^{3}p^{*}\le\int_{C}w(\bm p^{*})\,d^{3}p^{*},
  \label{eq:anderson}
\end{equation}
where $C+\bm y$ is $C$ translated by $\bm y$. In words: moving a symmetric window off
the center of a symmetric peak can only lose probability. The window gives up points
near the top of the peak and gains points lower down. Integrating Eq.~\eqref{eq:conv}
over $B$ and exchanging the order of integration,
\begin{align}
  p^{\rm PbPb}&=\int k(\bm y)\left[\int_{B}w^{pp}(\bm p^{*\prime}-\bm y)\,d^{3}p^{*\prime}\right]d^{3}y
  \notag\\
  &=\int k(\bm y)\left[\int_{B-\bm y}w^{pp}(\bm p^{*})\,d^{3}p^{*}\right]d^{3}y,
  \label{eq:pPbPb}
\end{align}
the second form following from the change of variable $\bm p^{*}=\bm p^{*\prime}-\bm y$, which maps
$B$ onto the ball $B-\bm y$ centered at $-\bm y$. The ball $B$ is convex and symmetric,
so Eq.~\eqref{eq:anderson} with $C=B$, $w=w^{pp}$ and displacement $-\bm y$ bounds
each square bracket by $\int_{B}w^{pp}\,d^{3}p^{*}=p^{pp}$. Using then
$\int k\,d^{3}y=1$,
\begin{equation}
  p^{\rm PbPb}\le p^{pp}.
  \label{eq:smear}
\end{equation}
The inequality is exact. It holds for any $p^{*}_{\max}$ and for any distribution of
the transfers, and it rests only on the assumption on $w^{pp}$ stated above.

A Gaussian example shows the size of the effect. Take
\begin{equation}
  w^{pp}(\bm p^{*})=\frac{e^{-p^{*2}/2\sigma^{2}}}{(2\pi\sigma^{2})^{3/2}},
  \qquad
  k(\bm y)=\frac{e^{-y^{2}/2\Delta^{2}}}{(2\pi\Delta^{2})^{3/2}}\,,
  \label{eq:gaussdef}
\end{equation}
both normalized to one, and $w^{pp}$ symmetric and unimodal. When $p^{*}_{\max}$ is small
compared with the widths, the integrand of Eq.~\eqref{eq:Prho} is nearly constant on
$B$, $p^{S}\simeq\frac{4\pi}{3}p^{*3}_{\max}\,w^{S}(0)$, and the ratio
$p^{\rm PbPb}/p^{pp}$ becomes $w^{\rm PbPb}(0)/w^{pp}(0)$. Setting $\bm p^{*\prime}=0$ in
Eq.~\eqref{eq:conv} and inserting Eq.~\eqref{eq:gaussdef},
\begin{equation}
  w^{\rm PbPb}(0)=\frac{1}{(2\pi\sigma^{2})^{3/2}(2\pi\Delta^{2})^{3/2}}
  \int e^{-y^{2}/2s^{2}}\,d^{3}y
  \label{eq:gaussint}
\end{equation}
since the two exponents add, with $1/s^{2}\equiv1/\sigma^{2}+1/\Delta^{2}$. The
integral is the Gaussian one, $\int e^{-y^{2}/2s^{2}}d^{3}y=(2\pi s^{2})^{3/2}$, and
$s^{2}=\sigma^{2}\Delta^{2}/(\sigma^{2}+\Delta^{2})$, so that
$w^{\rm PbPb}(0)=[2\pi(\sigma^{2}+\Delta^{2})]^{-3/2}$. Dividing by
$w^{pp}(0)=(2\pi\sigma^{2})^{-3/2}$,
\begin{equation}
  \frac{p^{\rm PbPb}}{p^{pp}}\simeq\frac{w^{\rm PbPb}(0)}{w^{pp}(0)}
  =\left(\frac{\sigma^{2}}{\sigma^{2}+\Delta^{2}}\right)^{3/2}<1
  \label{eq:gauss}
\end{equation}
for any $\Delta>0$. The medium turns a peak of width $\sigma$ into one of width
$\sqrt{\sigma^{2}+\Delta^{2}}$: lower and broader, with the same integral.
The assumption on $w^{pp}$ is tested in Appendix~\ref{sec:dcpc-anderson} on the
same-event $D^{0}\bar D^{*0}$ pairs of the PACIAE $pp$ simulation: their density in
$\bm p^{*}$ decreases from threshold, Fig.~\ref{fig:Qdens}, is symmetric, Fig.~\ref{fig:Qsym}, and satisfies Eq.~\eqref{eq:anderson} directly for $p^{*}_{\max}=0.3\GeV$, Eq.~\eqref{eq:andersontest}.

\section{Simulation with PACIAE}
\label{sec:paciae}

The results in Secs.~\ref{sec:MC} and~\ref{sec:raa} follow from general properties of the
problem. We now test these conclusions with a full simulation of $pp$ and Pb--Pb
collisions at $\sqrt{s_{NN}}=5.02$~TeV. The Monte Carlo generator follows each charm meson
from the hard scattering through the partonic phase, hadronization and the
hadronic phase, and provides its momentum and space-time coordinates at every
stage. The near-threshold $\DDs$ pairs can then be counted directly in the two
systems, with the analytic results above as a guide to what the counting should
show.

\subsection{The PACIAE model}
\label{sec:paciae-model}

PACIAE~\cite{Sa:2011ye,Lei:2023srp,Lei:2024kam} is a parton and hadron cascade
model for $pp$, $pA$ and $AA$ collisions, built on \textsc{Pythia}. An event
evolves in four stages:
\begin{enumerate}
\item \emph{Initial partonic state.} A nucleus--nucleus collision is decomposed
      into nucleon--nucleon collisions according to the collision geometry. In
      the \textsc{Pythia}~8 version of the model the heavy-ion initial state is
      generated with Angantyr~\cite{Bierlich:2018xfw}, and the strings are broken
      up into quarks and gluons, which form the initial partonic state.
\item \emph{Partonic rescattering.} The partons scatter with leading-order
      perturbative QCD $2\to2$ cross sections, until the partonic system
      freezes out.
\item \emph{Hadronization.} The partons are hadronized with the Lund string
      fragmentation model (a coalescence model is also available).
\item \emph{Hadronic rescattering.} The hadrons undergo two-body collisions until
      hadronic freeze-out.
\end{enumerate}
A $pp$ collision follows the same chain with a single nucleon--nucleon collision.
We call stage 3 the state of the event at the end of hadronization, before
hadronic rescattering, and stage 4 the state after the hadronic cascade, i.e.\
after the third and the fourth step above.

We use PACIAE~4.0 (release 4.003)~\cite{Lei:2024kam} with
\textsc{Pythia}~8.318~\cite{Bierlich:2022pfr}. All parameters are left at their
default values, with the Monash 2013 tune, except the following:
\begin{itemize}
\item In $pp$, hadronization uses rope hadronization with flavor ropes~\cite{Bierlich:2014xba} (\texttt{kjp22}=6), and color reconnection uses the QCD-based scheme of Ref.~\cite{Christiansen:2015yqa} (\texttt{i\_color\_reconnection}=15).
\item In Pb--Pb, the strings of each nucleon--nucleon collision are fragmented
      with the default string tension, with the default MPI-based color
      reconnection and EPS09 LO nuclear parton distributions for
      $^{208}$Pb~\cite{Eskola:2009uj}. The time accuracy of the hadronic
      rescattering, \texttt{adj1(11)}, is lowered from its default $0.1\fm/c$ to
      $10^{-5}\fm/c$. In the dense hadronic phase that follows hadronization many
      collisions occur within short time intervals; a finer time step resolves
      their ordering and avoids missed collisions, which act directly on the
      relative positions and momenta of the $\DDs$ pairs.
\end{itemize}
For the analysis of the $X(3872)$ the $D$ and $D^{*}$ mesons are kept stable;
$b$ hadrons are kept stable throughout, so that all charm mesons are prompt.

We have checked the simulation against the prompt $D^{0}$ spectra measured by CMS
in $pp$ and Pb--Pb collisions at $\sqrt{s_{NN}}=5.02$~TeV~\cite{CMS:D0pp5}. For
this comparison the $D^{*}$ mesons are allowed to decay, since the measured
prompt yield includes the $D^{*}\to D^{0}$ feed-down. In the model, the $pp$ cross
section is the yield per event times the cross section of the generated process,
and the Pb--Pb yield per event is divided by
$T_{AA}=\langle\Ncoll\rangle/\sigma_{NN}$, both from the simulation.
The comparison is restricted to $\pT\le25\GeV$, the range relevant here. For a
$\DDs$ pair near threshold the two mesons move with the velocity of the pair, so
\begin{equation}
  \pT^{D}\simeq\frac{m_{D^{0}}}{m_{D^{0}}+m_{D^{*0}}}\,\pTp\approx0.48\,\pTp
  \label{eq:pTD}
\end{equation}
up to corrections of relative order $p^{*}/m_{D}$. For the CMS window
$15\le\pTp\le50\GeV$ the $D$ mesons have $7\lesssim\pT^{D}\lesssim24\GeV$, so
$\pT\le25\GeV$ covers all of them.

\begin{figure}[t]
  \centering
  \includegraphics[width=\columnwidth]{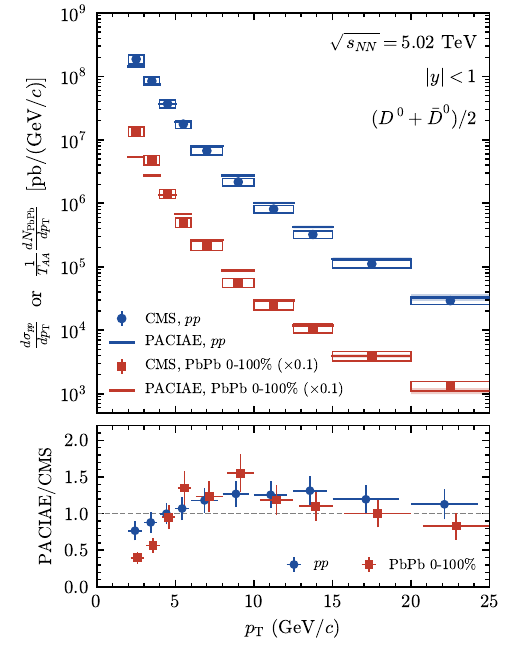}
  \caption{Prompt $(D^{0}+\bar D^{0})/2$ production at $|y|<1$ in $pp$
  ($d\sigma/d\pT$) and Pb--Pb collisions at $0$--$100\%$ centrality
  ($T_{AA}^{-1}\,dN/d\pT$, scaled by $0.1$) at $\sqrt{s_{NN}}=5.02$~TeV: CMS
  data~\cite{CMS:D0pp5} (markers) and PACIAE (lines). Bottom: ratio PACIAE/CMS.
  CMS: bars are statistical and boxes systematic uncertainties; the global
  uncertainties, $2.5\%$ in $pp$ and $^{+3.6}_{-4.1}\%$ in Pb--Pb, are not shown.
  PACIAE: $10^{7}$ minimum-bias $pp$ events, with the non-diffractive cross
  section $47.72$~mb, and $1.5\times10^{5}$ minimum-bias Pb--Pb events, with
  $T_{AA}=5.50\,\mathrm{mb}^{-1}$ (CMS: $5.61\,\mathrm{mb}^{-1}$~\cite{CMS:D0pp5}); the bands are
  statistical. In the ratio, the vertical bars are the PACIAE statistical and the
  CMS statistical and systematic uncertainties added in quadrature, and the
  horizontal bars the bin widths.}
  \label{fig:D0spectra}
\end{figure}

Figure~\ref{fig:D0spectra} shows the result. In $pp$ the model is $20\%$ below
the data at $2<\pT<3\GeV$ and agrees within $30\%$ above; in Pb--Pb it is a
factor $1.8$--$2.5$ below the data at $\pT<4\GeV$ and within $0.8$--$1.55$ of
the data above. In the range of Eq.~\eqref{eq:pTD}, $7\lesssim\pT\lesssim24\GeV$,
the ratio to the data is
compatible with unity within about two standard deviations.

\subsection{Coalescence with sharp cuts: the DCPC model}
\label{sec:dcpc}

The simplest way to count molecules in a transport model is the dynamically
constrained phase-space coalescence (DCPC) model, introduced for light nuclei in
$pp$ collisions~\cite{Yan:2011fq}, it has been applied with PACIAE to study the nuclear
modification factors of the deuteron and antideuteron in Pb--Pb collisions~\cite{Liu:2022vbg} and to the $X(3872)$ in $pp$ collisions at $\sqrt{s}=7$ and $13$~TeV~\cite{Xu:2021drf} and in Pb--Pb collisions at
$\sqrt{s_{NN}}=5.02$~TeV~\cite{Xu:2025bpg}. The yield of a $\DDs$ bound state is the
phase-space integral
\begin{align}
  Y_X&=\int\frac{d^{3}r_{1}\,d^{3}p_{1}\,d^{3}r_{2}\,d^{3}p_{2}}{h^{6}}\;\delta_{12}\,,\notag\\
  \delta_{12}&=
  \begin{cases}
    1 & |M_{12}-m_X|\le\Delta m,\ r_{12}\le R_{0}\,,\\
    0 & \text{otherwise},
  \end{cases}
  \label{eq:dcpc}
\end{align}
where $M_{12}$ is the invariant mass of the pair and $r_{12}$ the distance between
the two mesons. In practice the integral is a sum over the $D^{0}\bar D^{*0}$ (and
charge-conjugate) pairs of each simulated event. The two constraints are the only
input on the structure of the state. In Refs.~\cite{Xu:2021drf,Xu:2025bpg} the mass
window is half the width of the $X(3872)$, $\Delta m=1.95$ and $0.595\MeV$ respectively,
and the radius $R_{0}$ classifies the structure: for a molecule it ranges from $\sim1.5$ to $10\fm$~\cite{Xu:2021drf,Xu:2025bpg}.

We use Eq.~\eqref{eq:dcpc} with both constraints imposed in the rest frame of the
pair, with the two positions taken at equal time in that frame:
\begin{equation}
  \delta_{12}=\Theta(r^{*}_{\max}-r^{*})\,\Theta(p^{*}_{\max}-p^{*}),
  \label{eq:dcpcours}
\end{equation}
with $r^{*}$ the distance of the mesons and $p^{*}$ the momentum of either of them.
Since $M_{12}=\sqrt{m_{D^{0}}^{2}+p^{*2}}+\sqrt{m_{D^{*0}}^{2}+p^{*2}}$ grows
monotonically with $p^{*}$, the cut on $p^{*}$ is a cut on the invariant mass:
\begin{equation}
  M_{12}-(m_{D^{0}}+m_{D^{*0}})\le\Delta M(p^{*}_{\max})\simeq\frac{p^{*2}_{\max}}{2\mu}\,,
  \label{eq:dM}
\end{equation}
with $\mu$ the reduced mass; since $m_X$ lies within $0.1\MeV$ of the threshold, this
is the window of Eq.~\eqref{eq:dcpc} up to that shift. We take
$p^{*}_{\max}=0.6\GeV$, that is $\Delta M=0.18\GeV$, twice the loose cut
$p^{*}_{\max}=0.3\GeV$ used in Secs.~\ref{sec:formation}--\ref{sec:raa}. With the simulated pairs at hand, we take the
widest window motivated in the literature, so as to check the whole near-threshold
region with as many pairs as possible: in the Pb--Pb sample at stage 3, the region
$r^{*}<10\fm$ contains $21$ pairs with $p^{*}<0.6\GeV$ and $4$ with $p^{*}\le0.3\GeV$. The
window follows Ref.~\cite{Artoisenet:2009wk}, where the cutoff on the relative momentum
is set by the range $\Lambda$ of the interaction between the charm mesons, not by the
binding momentum, as $k_{\max}\simeq2.7\Lambda$; for $\Lambda=m_\pi/2$--$2m_\pi$ this
gives $k_{\max}\simeq0.18$--$0.73\GeV$. The loose cut $p^{*}\le0.3\GeV$ covers the
lower part of this range, while $p^{*}_{\max}=0.6\GeV$ extends over
most of it. Where the simulation is compared with Sec.~\ref{sub:comb}, we also give the
results for $p^{*}\le0.3\GeV$. For
$r^{*}_{\max}$ we take $10\fm$, the upper end of the molecular range of
Refs.~\cite{Xu:2021drf,Xu:2025bpg}. The regions $r^{*}<2.5\fm$ and
($r^{*}<50\fm$, $p^{*}<3\GeV$) are used below as diagnostics of short distances and
of a wide region.

The narrow mass windows of Refs.~\cite{Xu:2021drf,Xu:2025bpg} correspond by
Eq.~\eqref{eq:dM} to $p^{*}\lesssim61$ and $34\MeV$, close to the $k_{\max}=35\MeV$
of Ref.~\cite{Bignamini:2009sk}. In our samples this region is practically empty: for
$p^{*}<50\MeV$, at any $r^{*}$, we find 3 pairs in $pp$, with
$\sigma_{pp}=2.9\times10^{-3}$~nb, and none in Pb--Pb, where a single pair would
correspond to $R_{AA}(X)\simeq50$. We do not consider it further.

The nuclear modification factor of the $X(3872)$ in the DCPC model is
\begin{equation}
  R_{AA}(X)=\frac{N_{\rm thr}^{\rm PbPb}}{T_{AA}\,\sigma_{pp}}\,,
  \label{eq:Rdcpc}
\end{equation}
where $N_{\rm thr}^{\rm PbPb}$ is the number of same-event pairs per Pb--Pb event and
$\sigma_{pp}$ the $pp$ cross section, both in the same region of $(r^{*},p^{*})$ and
in the CMS window $15\le\pTp\le50\GeV$, $|y|\le1.6$; the region plays the role of the
near-threshold window of Sec.~\ref{sub:decomp}. With
$T_{AA}=\langle\Ncoll\rangle/\sigma_{NN}$ and $N_{\rm thr}^{pp}=\sigma_{pp}/\sigma_{NN}$
the number of pairs per $pp$ event, $R_{AA}(X)=N_{\rm thr}^{\rm PbPb}/(\langle\Ncoll
\rangle N_{\rm thr}^{pp})$, as in Eqs.~\eqref{eq:NXpp} and~\eqref{eq:RAAX}.

\subsection{Event samples}
\label{sec:dcpc-samples}

\begin{table*}[t]
\centering
\renewcommand{\arraystretch}{1.25}
\begin{tabular}{l l r r r}
\toprule
System & Sample & $\sigma_{i}$ (mb) & Events & Pairs \\
\midrule
$pp$ & $\hat p_{\rm T}=5$--$8\GeV$     & $19.12$      & $4.0\times10^{6}$  & \\
     & $\hat p_{\rm T}=8$--$10\GeV$    & $2.754$      & $14.0\times10^{6}$ & \\
     & $\hat p_{\rm T}=10$--$13\GeV$   & $1.423$      & $14.0\times10^{6}$ & \\
     & $\hat p_{\rm T}=13$--$16\GeV$   & $0.4826$     & $14.0\times10^{6}$ & \\
     & $\hat p_{\rm T}=16$--$24\GeV$   & $0.3257$     & $4.4\times10^{6}$  & \\
     & $\hat p_{\rm T}=24$--$50\GeV$   & $8.10\e{-2}$ & $4.4\times10^{6}$  & \\
     & $\hat p_{\rm T}=50$--$100\GeV$  & $3.86\e{-3}$ & $4.0\times10^{6}$  & \\
     & $\hat p_{\rm T}=100$--$200\GeV$ & $1.67\e{-4}$ & $4.0\times10^{6}$  & \\
\cmidrule(lr){2-5}
     & total                           &              & $62.8\times10^{6}$ & $96\,719$ \\
\midrule
Pb--Pb $0$--$90\%$ & stage 3 (after hadronization), all productions & & $1\,101\,500$ & $43\,357$ \\
                   & stage 4 (after the hadronic cascade), dedicated production & & $900\,000$ & $27\,286$ \\
\bottomrule
\end{tabular}
\caption{Simulated samples at $\sqrt{s_{NN}}=5.02$~TeV. $pp$: slices of
$\hat p_{\rm T}$ with the cross section $\sigma_{i}$ computed by \textsc{Pythia}
(statistical uncertainty below $0.03\%$); each event is weighted by
$\sigma_{i}/N_{i}$. Pb--Pb: minimum bias, $0$--$90\%$ centrality, with
$\langle\Ncoll\rangle=291.5$, $\sigma_{NN}=47.72$~mb and
$T_{AA}=\langle\Ncoll\rangle/\sigma_{NN}=6.11\,\mathrm{mb}^{-1}$. Pairs: same-event
$D^{0}\bar D^{*0}$ pairs (and charge conjugates) in the window
$15\le\pTp\le50\GeV$, $|y|\le1.6$: in $pp$ at stage 3, in Pb--Pb at the stage of each set.}
\label{tab:samples}
\end{table*}

The samples used for the $X(3872)$ analysis are listed in Table~\ref{tab:samples}. They
are distinct from those of Fig.~\ref{fig:D0spectra}; the $D$ and $D^{*}$ mesons are
stable.

In $pp$, pairs with $\pTp\ge15\GeV$ are rare in minimum-bias events. The hard
$2\to2$ QCD processes are therefore generated in eight non-overlapping slices of
$\hat p_{\rm T}$, the transverse momentum of the outgoing partons in the rest frame
of the hard scattering. Each event of slice $i$ enters with the weight
$\sigma_{i}/N_{i}$, where $\sigma_{i}$ is the cross section of the slice computed by
\textsc{Pythia} and $N_{i}$ the number of events, so that a pair cross section is
$\sigma_{pp}=\sum_{i}(\sigma_{i}/N_{i})\,n_{i}$ with $n_{i}$ the number of pairs in
slice $i$. The contribution of the slices falls quickly toward low $\hat p_{\rm T}$:
the $5$--$8\GeV$ slice gives $1.1\%$ of the pair cross section in the kinematic
window and no pair in the regions of Table~\ref{tab:reg3}.

In Pb--Pb, the two stages of the evolution are studied with two sets. Stage~3 is the
state after hadronization and before the hadronic cascade; the positions of the
mesons are those at which they are produced. It is analyzed with all the productions,
$1\,101\,500$ events. Stage~4 is the state after the hadronic cascade. Its analysis
needs, for each charm meson, the space-time point of its last hadronic interaction
and the times of its collisions in the cascade, which are recorded only in a
dedicated production of $900\,000$ events. In $pp$ the two stages differ by $2$--$3\%$
in the wide regions and by $5$--$16\%$ in the innermost ones; each Pb--Pb stage is
normalized to the $pp$ cross section of the same stage.

\subsection{Combinatorial and correlated pairs}
\label{sec:dcpc-comb}

In Pb--Pb a pair can be formed by charm mesons from the same hard vertex
(\emph{correlated}) or from two different vertices (\emph{combinatorial}), as in
Sec.~\ref{sub:comb}. The combinatorial yield is estimated by event mixing: each $D$
of an event is paired with the $\bar D^{*}$ of the $10$ events of the same production
closest in multiplicity, with weight $1/10$. Mixed pairs share no vertex by
construction. The number of mixed pairs per event in a region is therefore the
estimate of $N^{\rm comb}$, the cross-vertex term of Eq.~\eqref{eq:NthrAA}, and
\begin{equation}
  R_{AA}^{\rm pair}=\frac{N_{\rm thr}^{\rm PbPb}-N^{\rm comb}}{T_{AA}\,\sigma_{pp}},\qquad
  f_{\rm comb}=\frac{N^{\rm comb}}{N_{\rm thr}^{\rm PbPb}}
  \label{eq:mix}
\end{equation}
are the simulated same-vertex term, Eq.~\eqref{eq:Rpairdef}, and the combinatorial
fraction, and $\Delta R_{AA}^{\rm comb}=R_{AA}(X)-R_{AA}^{\rm pair}=R_{AA}(X)\,
f_{\rm comb}$ is the cross-vertex term. Coalescence does not distinguish the origin of
the pair, so the $X(3872)$ yield is given by $R_{AA}(X)$. Uncertainties are computed by jackknife over blocks of events, which accounts for several pairs in the same event and for the correlation between same-event and mixed
samples; Pb--Pb and $pp$ uncertainties are added in quadrature.

\subsection{Results at hadronization}
\label{sec:dcpc-stage3}

The results at stage 3 are summarized in Table~\ref{tab:reg3}.

\begin{table*}[t]
\centering
\renewcommand{\arraystretch}{1.25}
\begin{tabular*}{\textwidth}{@{\extracolsep{\fill}} l r c c c c c}
\toprule
Region & Pairs & $\sigma_{pp}$ (nb) & $R_{AA}(X)$ & $R_{AA}^{\rm pair}$ & $f_{\rm comb}$ & $\Delta R_{AA}^{\rm comb}$ \\
\midrule
$r^{*}<2.5\fm$, $p^{*}<0.6\GeV$           & 11   & $0.76\pm0.22$ & $2.14\pm0.90$ & $2.12\pm0.89$ & $0.009\pm0.010$ & $0.020\pm0.020$ \\
$2.5\le r^{*}<10\fm$, $p^{*}<0.6\GeV^{\dagger}$ & 10 & $3.53\pm0.44$ & $0.42\pm0.14$ & $0.40\pm0.14$ & $0.060\pm0.025$ & $0.025\pm0.011$ \\
$r^{*}<10\fm$, $p^{*}<0.6\GeV$            & 21   & $4.29\pm0.51$ & $0.73\pm0.18$ & $0.70\pm0.18$ & $0.033\pm0.013$ & $0.024\pm0.009$ \\
$r^{*}<50\fm$, $p^{*}<3\GeV$              & 1741 & $196.7\pm3.6$ & $1.32\pm0.04$ & $0.32\pm0.03$ & $0.75\pm0.02$   & $0.99\pm0.02$ \\
\bottomrule
\end{tabular*}
\caption{DCPC at stage 3 (after hadronization), Pb--Pb $0$--$90\%$ ($1\,101\,500$
events) over $pp$, in the window $15\le\pTp\le50\GeV$, $|y|\le1.6$. Pairs: number of
same-event Pb--Pb pairs; $\sigma_{pp}$: $pp$ cross section of the region;
$R_{AA}(X)$ from Eq.~\eqref{eq:Rdcpc}, $R_{AA}^{\rm pair}$ and $f_{\rm comb}$ from
Eq.~\eqref{eq:mix}, $\Delta R_{AA}^{\rm comb}=R_{AA}(X)-R_{AA}^{\rm pair}$. $^{\dagger}$Shell
between the first and third rows; Poisson uncertainties.}
\label{tab:reg3}
\end{table*}

Concerning the normalization of the $pp$ reference, in the region $r^{*}<10\fm$,
$p^{*}<0.6\GeV$ the $pp$ pair cross section is $\sigma_{pp}=4.29\pm0.51$~nb. The
prompt $X(3872)$ cross section in the same window has not been measured. We estimate it
from the CMS measurement at $\sqrt{s}=7$~TeV, $\sigma(X)\Bx=1.06\pm0.11\pm0.15$~nb for
$10<\pT<30\GeV$ and $|y|<1.2$~\cite{CMS:2013pp}, which with
$\Bx=(4.3\pm1.4)\%$~\cite{ParticleDataGroup:2026mpi} gives $\sigma(X)=24.7\pm2.6\pm3.5\pm8.0$~nb. We
transport it to $\sqrt{s}=5.02$~TeV, $|y|\le1.6$ and $15\le\pT\le50\GeV$ with the
energy, rapidity and transverse-momentum dependence of prompt $J/\psi$ production
measured by CMS at the two energies~\cite{CMS:2015lbl,CMS:charmonium}, to give
\begin{equation}
  \sigma(X)\simeq3.3\pm0.5\,({\rm exp})\pm0.4\,({\rm extr})\pm1.1\,(\Bx)\ {\rm nb}.
  \label{eq:sigX502}
\end{equation}
The pair cross section is compatible with it, so the condition
$N_{\rm thr}^{pp}\ge N_X^{pp}$ on which Eq.~\eqref{eq:pmin} rests is satisfied in
PACIAE in this region. It is satisfied also in the window $p^{*}\le0.3\GeV$ of
Eq.~\eqref{eq:MCthr}: there the pair cross section is
$2.7\pm0.4$~nb without a spatial cut, compatible with Eq.~\eqref{eq:sigX502}, against
the deficit of a factor $\sim30$ found in the Monte Carlo of Eq.~\eqref{eq:MCthr};
with $r^{*}<10\fm$ it is $1.07\pm0.25$~nb, a factor $3$ below. The window
$r^{*}<10\fm$, $p^{*}<0.6\GeV$ thus contains enough pairs in $pp$ to account for the
measured $X(3872)$ yield, provided the $X(3872)$ is formed from them; we return to this
condition in the next subsection. The pairs in this region have
$\langle\pTp\rangle\simeq18.5\GeV$, so by Eq.~\eqref{eq:pTD} each meson carries
$\pT^{D}\simeq9\GeV$. Between this value and $\pT=\pTp$, at which
Eq.~\eqref{eq:pairbound} evaluates it, the measured $R_{AA}(D^{0})$ is
$0.26$--$0.35$ in the $0$--$100\%$ class~\cite{CMS:D0pp5}; this is the reference for
$R_{AA}^{\rm pair}$.

At short distances, $r^{*}<2.5\fm$, $R_{AA}(X)=2.14\pm0.90$, well above
$R_{AA}(D^{0})$ and at variance with Eq.~\eqref{eq:pairbound}. The excess is not
combinatorial: $f_{\rm comb}=0.009\pm0.010$, so it is carried by correlated pairs,
which according to Eq.~\eqref{eq:pairbound} should only be depleted by the medium.
We study its origin in Sec.~\ref{sec:dcpc-excess}. Outside it, in the shell
$2.5\le r^{*}<10\fm$, $R_{AA}(X)=0.42\pm0.14$, in line with $R_{AA}(D^{0})$.

\begin{figure}[t]
  \centering
  \includegraphics[width=\columnwidth]{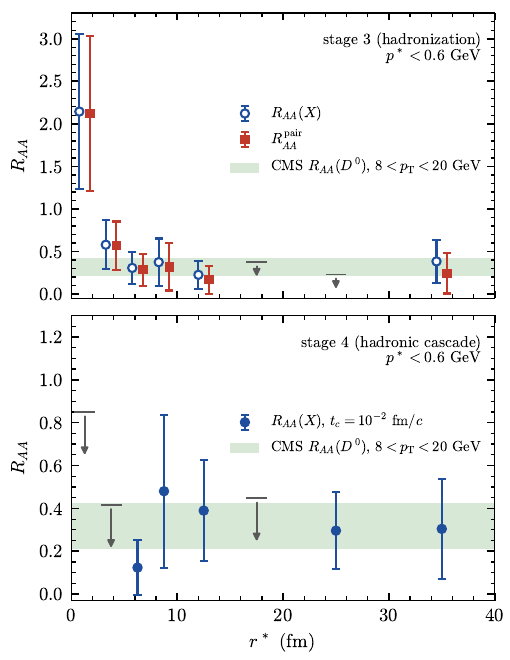}
  \caption{$R_{AA}(X)$, Eq.~\eqref{eq:Rdcpc}, in shells of $r^{*}$ (edges $0$, $2.5$,
  $5$, $7.5$, $10$, $15$, $20$, $30$, $40\fm$) with $p^{*}<0.6\GeV$, in the window
  $15\le\pTp\le50\GeV$, $|y|\le1.6$. Top: stage 3, $R_{AA}(X)$ (open circles) and
  $R_{AA}^{\rm pair}$ (squares, shifted for clarity), $1\,101\,500$ Pb--Pb events. Bottom:
  stage 4 with $t_{c}=10^{-2}\fm/c$, $R_{AA}(X)$, $900\,000$ Pb--Pb events; the $pp$
  reference is taken at the same stage. Arrows: $95\%$ C.L. upper limits on
  $R_{AA}(X)$ for shells with no Pb--Pb pair. Uncertainties ar Poissonian. Band: CMS
  $R_{AA}(D^{0})$ at $0$--$100\%$ centrality for $8<\pT<20\GeV$, the range from
  $\pT^{D}$ to $\pTp$ of the pairs, including the total
  uncertainties~\cite{CMS:D0pp5}.}
  \label{fig:Rprofile}
\end{figure}

Figure~\ref{fig:Rprofile} (top) resolves $R_{AA}(X)$ in shells of $r^{*}$: the excess is
confined to the first shell, $r^{*}<2.5\fm$. Without it, the shells from $2.5$ to $40\fm$ give together $R_{AA}(X)=0.25\pm0.07$, in line with the measured $R_{AA}(D^{0})$, and $R_{AA}^{\rm pair}$ follows $R_{AA}(X)$ within the uncertainties.

In the molecular region, $r^{*}<10\fm$, $p^{*}<0.6\GeV$,
$R_{AA}(X)=0.73\pm0.18$: taken at face value, at the moment of hadronization the
$X(3872)$ would be compatible with no suppression within $1.5$ standard deviations. About
half of this value, however, comes from the short-distance excess: 11 of the 21
Pb--Pb pairs have $r^{*}<2.5\fm$, and without them $R_{AA}(X)$ is that of the shell,
$0.42\pm0.14$.

For the wide region, $r^{*}<50\fm$, $p^{*}<3\GeV$ the short-distance pairs are
a small fraction of the total and the excess is diluted: the correlated part,
$R_{AA}^{\rm pair}=0.32\pm0.03$, is in line with $R_{AA}(D^{0})$, as expected from
Eq.~\eqref{eq:pairbound}. $R_{AA}(X)=1.32\pm0.04$ is instead dominated by
combinatorial pairs, $f_{\rm comb}=0.75\pm0.02$. From $r^{*}<10\fm$, $p^{*}<0.6\GeV$
to this region the correlated yield grows by a factor $\simeq20$, since correlated pairs are concentrated near threshold, and the combinatorial one by $\simeq1900$. Pairs from different vertices thus become important only far from threshold, where no molecule is formed; this is the situation assumed in Sec.~\ref{sub:comb}, where the combinatorial term was evaluated for a near-threshold window.

We note that in the molecular region the
combinatorial contribution is $\Delta R_{AA}^{\rm comb}=0.024\pm0.009$; for
$p^{*}\le0.3\GeV$, the loose window of Eq.~\eqref{eq:final}, no mixed
pair falls in the region and the contribution is below $0.04$ at $95\%$~C.L. Both
are of the order of $\Delta R_{AA}^{\rm comb}\le7.3\times10^{-3}$ in Eq.~\eqref{eq:final},
evaluated for the same $0$--$90\%$ class, and the second is compatible with it. Only
the order of magnitude can be compared, for three reasons: Eq.~\eqref{eq:final} has no
spatial constraint, while the cut $r^{*}<10\fm$ removes pairs from distant vertices;
the simulation has $\langle\Ncoll\rangle=291$ instead of $425$, because it is
normalized to the non-diffractive rather than to the inelastic cross section; and
$p^{*}\le0.6\GeV$ is a phase-space volume eight times
larger than that of $p^{*}\le0.3\GeV$, which alone brings the bound to $\approx0.06$.
These effects act in opposite directions. Like Eq.~\eqref{eq:final}, the simulation includes nuclear
shadowing, through the EPS09 parton distributions of the Pb--Pb events.

Finally, we analyze the influence of the hadronic phase. Stage 3 counts the pairs at the moment they are produced,
but a molecule bound by $B\simeq0.1\MeV$ is not formed at that moment: by
Eq.~\eqref{eq:tauhierarchy} its formation time exceeds the lifetime of the fireball.
Even if the $X(3872)$ were formed instantly at hadronization, preserving a value of $R_{AA}(X)$
close to the stage-3 one would require that the hadronic phase does not remove pairs
from the window or that the pairs removed are replaced exactly, by detailed balance.
By Eq.~\eqref{eq:pairbound} the medium can only deplete same-vertex pairs, and the
balance is not expected to hold in an expanding hadron gas: as the gas dilutes the
collision rate drops, and a pair scattered out of the window is less and less likely
to be scattered back. In the next subsection we follow the pairs through the hadronic
cascade and count those that remain in the window as a function of time.

\subsection{Formation time and the hadronic cascade}
\label{sec:dcpc-stage4}

\begin{figure}[t]
  \centering
  \includegraphics[width=\columnwidth]{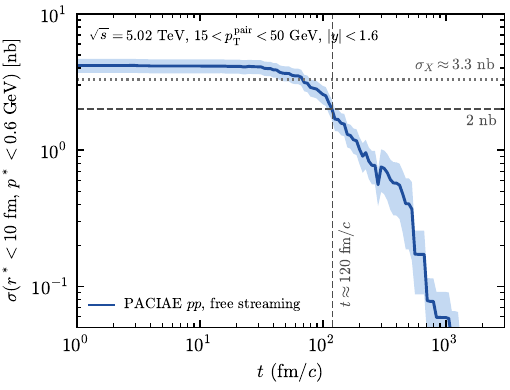}
  \caption{PACIAE $pp$ cross section of $\DDs$ pairs with $r^{*}<10\fm$ and
  $p^{*}<0.6\GeV$, in the window $15<\pTp<50\GeV$, $|y|<1.6$, at
  $\sqrt{s}=5.02$~TeV, versus the laboratory time $t$ of free streaming,
  Eq.~\eqref{eq:freestream}; the band is statistical. Dotted line: estimated prompt
  $X(3872)$ cross section, Eq.~\eqref{eq:sigX502}; dashed horizontal line: its lower end
  at one standard deviation; dashed vertical line: $t_{\max}=120\fm/c$.}
  \label{fig:sigmat}
\end{figure}

A pair counted in the window at hadronization
contributes to the $X(3872)$ yield only if it is still in the window when the $X(3872)$ forms.
In vacuum the two mesons stream apart: in the rest frame of the pair their separation
grows as
\begin{equation}
  \vec r^{\,*}(t)\simeq\vec r^{\,*}_{0}+\vec v_{\rm rel}\,\frac{t}{\gamma},\qquad
  v_{\rm rel}=p^{*}\Big(\frac{1}{E^{*}_{D}}+\frac{1}{E^{*}_{D^{*}}}\Big)
  \label{eq:freestream}
\end{equation}
where $t$ is the laboratory time, $\gamma=\mT\cosh y/M_{12}$ the Lorentz factor of
the pair and $E^{*}$ the energies in the pair rest frame. For $p^{*}=0.3\GeV$ and
$\gamma\simeq5$ a pair born at $r^{*}\simeq0$ leaves the region $r^{*}<10\fm$ after
$t\simeq160\fm/c$. Figure~\ref{fig:sigmat} shows the $pp$ cross section in the
region $r^{*}<10\fm$, $p^{*}<0.6\GeV$ when all pairs are propagated with
Eq.~\eqref{eq:freestream}, starting from the $pp$ stage-4 state. It stays at
$\simeq4.2$~nb up to $t\simeq30\fm/c$, falls below the central value of
Eq.~\eqref{eq:sigX502}, $3.3$~nb, at $t\simeq70\fm/c$, and below $2$~nb, the lower
end of Eq.~\eqref{eq:sigX502} at one standard deviation, at $t\simeq120\fm/c$
(between $110$ and $125\fm/c$ within the statistical band). If the $X(3872)$ were formed
later, the pairs left in the window could not account for the $X(3872)$ cross section. We
take
\begin{equation}
  t_{\max}=120\fm/c
  \label{eq:tmax}
\end{equation}
as the reference maximum formation time. It is more than an order of magnitude shorter
than the estimate $\tau\sim\gamma/2B\gtrsim4\times10^{3}\fm/c$ of Sec.~\ref{sec:formation}: in the
DCPC model with a fixed spatial cut, formation must be placed at $t\lesssim t_{\max}$
for the $pp$ cross section to be reproduced.

Let us discuss formation times in the hadronic cascade. In Pb--Pb mesons also scatter in
the hadron gas. A molecule bound by $B\simeq0.1\MeV$ cannot form while the gas is
dense, since any collision of one of its constituents breaks it. We therefore fix the
formation time $t_{c}$ by the fraction of hadronic collisions that have already taken
place: $t_{50}$, $t_{90}$ and $t_{95}$ are the times by which $50\%$, $90\%$ and
$95\%$ of the collisions of the hadronic cascade have occurred, half-way through the
cascade and when the gas has almost decoupled. They are not fixed parameters: they are
computed event by event from the collision history of the cascade, and therefore
follow its duration, which is longer in central events. On the clock of the cascade,
with $t=0$ at hadronization, their medians over the $0$--$90\%$ centrality sample, with the
$16\%$ and $84\%$ quantiles in parentheses, are
\begin{align}
  t_{50}&=2.0\ (1.1\text{--}2.8)\fm/c,\notag\\
  t_{90}&=8.6\ (4.8\text{--}11.8)\fm/c,\notag\\
  t_{95}&=13.8\ (6.8\text{--}19.0)\fm/c.
  \label{eq:tq}
\end{align}
The values of $t_{90}$ and $t_{95}$ are of the order of the lifetime of the fireball,
$\tau_F\sim10$--$20\fm/c$~\cite{ALICE:femto}, and of the decoupling time of
$10$--$11\fm/c$ extracted by ALICE from two-pion correlations in the $5\%$ most
central Pb--Pb collisions at $\sqrt{s_{NN}}=2.76$~TeV~\cite{ALICE:2011dyt}; our
sample is minimum bias, and our clock starts at hadronization rather than at the
collision.

At a given $t_{c}$ each $D$ and $\bar D^{*}$ is taken at the later of $t_{c}$ and its last collision: a meson that stopped scattering before $t_{c}$ is propagated freely to $t_{c}$. For $t_{c}\to0$ ($t_{c}=10^{-2}\fm/c$ in practice) each meson is taken at its last collision. This describes an $X(3872)$ formed immediately after hadronization: it is broken by any later collision of its constituents, and it contributes only if the pair is again in the window after the last collision. The $pp$ reference is taken at stage 4 in the same way.

\begin{table*}[t]
\centering
\renewcommand{\arraystretch}{1.25}
\begin{tabular}{l c c c c c @{\hspace{1.5em}} c c}
\toprule
 & & \multicolumn{4}{c}{$R_{AA}(X)$} & \multicolumn{2}{c}{$t_{c}=t_{\max}=120\fm/c$} \\
\cmidrule(lr){3-6} \cmidrule(lr){7-8}
Region & $\sigma_{pp}$ (nb) & $t_{c}=10^{-2}\fm/c$ & $t_{c}=t_{50}$ & $t_{c}=t_{90}$ & $t_{c}=t_{95}$ & $\sigma_{pp}$ (nb) & $R_{AA}(X)$ \\
\midrule
$r^{*}<2.5\fm$           & $0.64\pm0.20$ & $<0.85$ (0)         & $<0.85$ (0)         & $<0.85$ (0)         & $<0.85$ (0)         & $4\times10^{-5}$$^{\dagger}$ & -- \\
$2.5\le r^{*}<10\fm$     & $3.54\pm0.44$ & $0.15\pm0.09$ (3)   & $0.15\pm0.09$ (3)   & $0.15\pm0.09$ (3)   & $0.10\pm0.07$ (2)   & $2.04\pm0.35$ & $0.09\pm0.09$ (1) \\
$r^{*}<10\fm$            & $4.18\pm0.50$ & $0.13\pm0.08$ (3)   & $0.13\pm0.08$ (3)   & $0.13\pm0.08$ (3)   & $0.09\pm0.06$ (2)   & $2.04\pm0.35$ & $0.09\pm0.09$ (1) \\
\bottomrule
\end{tabular}
\caption{DCPC after the hadronic cascade (stage 4), Pb--Pb $0$--$90\%$ ($900\,000$
events) over $pp$, in the window $15\le\pTp\le50\GeV$, $|y|\le1.6$, for different
formation times $t_{c}$; all regions have $p^{*}<0.6\GeV$. The $pp$ cross section is the stage-4 one for
$t_{c}\le t_{95}$, where free streaming in $pp$ is negligible, and the one at
$120\fm/c$ in the last two columns. In parentheses: number of Pb--Pb pairs. With no
pair, the $95\%$ C.L. upper limit (3 pairs) is given. $^{\dagger}$A single $pp$
pair: $R_{AA}(X)$ is not defined.}
\label{tab:reg4}
\end{table*}

Table~\ref{tab:reg4} gives the results. The region of the excess
empties: at $r^{*}<2.5\fm$ there are 11 pairs at stage 3 and none at stage 4, for
any $t_{c}$, so the excess does not survive the hadronic cascade. In the molecular
region $R_{AA}(X)$ falls from $0.73\pm0.18$ at stage 3 to $0.13\pm0.08$
($<0.34$ at $95\%$~C.L.) for $t_{c}=10^{-2}\fm/c$, $t_{50}$ and $t_{90}$, and to
$0.09\pm0.06$ ($<0.27$) for $t_{95}$. It is the same in the shell
$2.5\le r^{*}<10\fm$, where $R_{AA}(X)$ falls from $0.42\pm0.14$ to $0.15\pm0.09$. Over the
whole range of formation times inside the cascade the result does not change: the
same few pairs remain in the window, and the later evolution of the medium does not
bring others in. Even an $X(3872)$ formed immediately
after hadronization, $t_{c}=10^{-2}\fm/c$, is suppressed in the same way. The
detailed balance needed to preserve the stage-3 value does not hold: the cascade
removes pairs from the window and, as the gas expands and dilutes, does not replace
them.

The bottom panel of Fig.~\ref{fig:Rprofile} shows where the pairs are lost. At
$t_{c}=10^{-2}\fm/c$ no pair remains at $r^{*}<5\fm$, where stage 3 had 16, while
the shells from $5$ to $40\fm$ give $R_{AA}(X)=0.25\pm0.08$, as at stage 3
($0.19\pm0.06$) and in line with $R_{AA}(D^{0})$. The cascade removes precisely the pairs that are close in space, those that matter for the formation of a molecule.

At $t_{c}=t_{\max}$ both systems are propagated to $120\fm/c$. The $pp$ cross
section in the molecular region halves, to $2.04\pm0.35$~nb, and one Pb--Pb pair
remains, $R_{AA}(X)=0.09\pm0.09$ ($<0.42$ at $95\%$~C.L.). For every formation
time between hadronization and $t_{\max}$ the simulation gives
$R_{AA}(X)\lesssim R_{AA}(D^{0})\approx0.4$, in agreement with
Eq.~\eqref{eq:RAAnum}.

\subsection{Relative momentum of the \texorpdfstring{$pp$}{pp} pairs and Anderson's theorem}
\label{sec:dcpc-anderson}

The smearing step of Sec.~\ref{sub:pair}, $p^{\rm PbPb}\le p^{pp}$,
Eq.~\eqref{eq:smear}, assumes that the vacuum density $w^{pp}(\bm p^{*})$ of the
same-vertex pairs in the window is symmetric and unimodal about $\bm p^{*}=0$
(Appendix~\ref{app:ball}). The simulation allows a test of this assumption: we use the
$96\,719$ same-event $D^{0}\bar D^{*0}$ pairs (and charge conjugates) of the $pp$
sample at stage 3, in the window $15\le\pTp\le50\GeV$, $|y|\le1.6$, with no
requirement on $r^{*}$, for a cross section of $888$~nb. For each pair
$\bm p^{*}$ is the momentum of the $D^{0}$ in the pair rest frame.

\begin{figure}[t]
  \centering
  \includegraphics[width=\columnwidth]{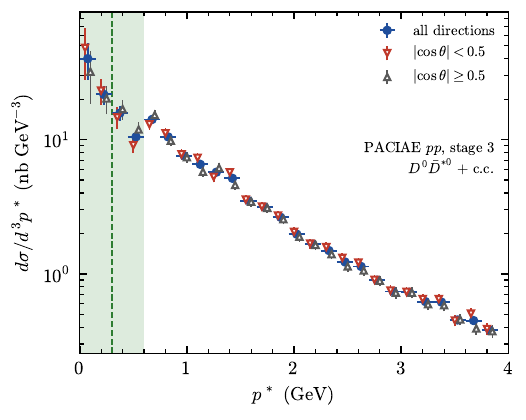}
  \caption{Density $d\sigma/d^{3}p^{*}$ of the same-event $D^{0}\bar D^{*0}$ pairs (and
  charge conjugates) in PACIAE $pp$ collisions at stage 3, in the window
  $15\le\pTp\le50\GeV$, $|y|\le1.6$, in bins of $0.15\GeV$ in $p^{*}$: averaged over
  directions (full circles), and for $\bm p^{*}$ transverse ($|\cos\theta|<0.5$) and
  parallel ($|\cos\theta|\ge0.5$) to the beam, with $\theta$ the angle between
  $\bm p^{*}$ and the beam axis in the pair rest frame. Band: $p^{*}<0.6\GeV$; dashed
  line: $p^{*}=0.3\GeV$. Statistical uncertainties.}
  \label{fig:Qdens}
\end{figure}

\emph{Decrease from threshold.} Figure~\ref{fig:Qdens} shows the density
$d\sigma/d^{3}p^{*}$ in bins of $0.15\GeV$ in $p^{*}$. Averaged over directions, it falls by two
orders of magnitude between $p^{*}=0$ and $4\GeV$, and it does so in the same way for
$\bm p^{*}$ transverse and parallel to the beam. The only departure from a monotonic
decrease is at $p^{*}=0.60$--$0.75\GeV$, where the density exceeds
that of the previous bin by $2.6\sigma$; the significance drops to $1.7\sigma$ with
bins of $0.2\GeV$, and we regard it as a fluctuation.

\begin{figure}[t]
  \centering
  \includegraphics[width=\columnwidth]{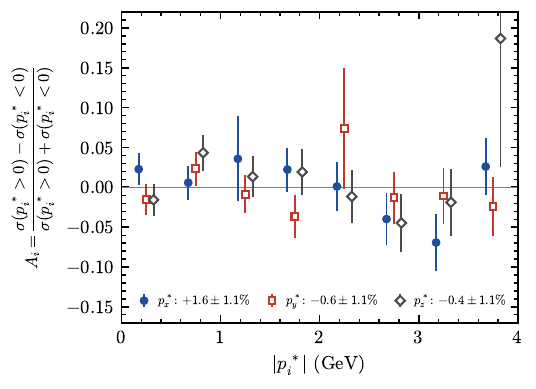}
  \caption{Asymmetry $A_{i}$ between positive and negative values of the components of
  $\bm p^{*}$ in the pair rest frame, for the pairs of Fig.~\ref{fig:Qdens}, in bins of
  $0.5\GeV$ in $|p^{*}_{i}|$; $z$ is the beam axis. Legend: asymmetries integrated over all
  $\bm p^{*}$. Statistical uncertainties.}
  \label{fig:Qsym}
\end{figure}

\emph{Symmetry.} Figure~\ref{fig:Qsym} shows, for each component of $\bm p^{*}$, the
asymmetry between positive and negative values. Integrated over all $\bm p^{*}$ the
asymmetries are $+1.6$, $-0.6$ and $-0.4\%$ for $p^{*}_x$, $p^{*}_y$ and $p^{*}_z$, each with a
statistical uncertainty of $1.1\%$, and in bins of $|p^{*}_i|$ they are compatible with
zero.

\emph{Displaced window.} Anderson's inequality, Eq.~\eqref{eq:anderson}, can also be
tested directly, by comparing the cross section in the ball $B=\{|\bm p^{*}|\le p^{*}_{\max}\}$ with that in the same ball displaced by $\bm y$. For $p^{*}_{\max}=0.3\GeV$, the loose cut of
the bound, the centered ball contains $2.7\pm0.4$~nb ($247$ pairs). Averaging over
displacements along the three axes in both directions, the ratio of the displaced to
the centered content is
\begin{equation}
  \frac{\int_{B+\bm y}w^{pp}\,d^{3}p^{*}}{\int_{B}w^{pp}\,d^{3}p^{*}}=
  0.94,\ 0.73,\ 0.52,\ 0.26,\ 0.09
  \label{eq:andersontest}
\end{equation}
for $|\bm y|=0.15$, $0.3$, $0.6$, $1.2$ and $2\GeV$, with uncertainties from $0.07$ to
$0.15$: it is below one and decreases with the displacement, as the theorem requires.
For the larger ball $p^{*}_{\max}=0.6\GeV$ ($12.4\pm0.8$~nb), the cut used in the
simulation, the ratio is
$1.06\pm0.02$ and $1.06\pm0.03$ at $|\bm y|=0.15$ and $0.3\GeV$, and $0.85$, $0.47$ and
$0.16$ at the larger displacements. The excess over one at small displacements is the
fluctuation at $p^{*}=0.60$--$0.75\GeV$ seen in Fig.~\ref{fig:Qdens}, which lies just outside
this ball; taken at face value, it would allow $p^{\rm PbPb}/p^{pp}$ to exceed one by
at most $6\%$ for that cut.

\subsection{The short-distance excess at hadronization}
\label{sec:dcpc-excess}

At stage 3, Table~\ref{tab:reg3}, Pb--Pb has an excess of $D^{0}\bar D^{*0}$ pairs at
$r^{*}<2.5\fm$: $R_{AA}(X)=2.14\pm0.90$ for $p^{*}<0.6\GeV$ and $2.22\pm0.61$ for
$0.6\le p^{*}<1\GeV$, against $R_{AA}(X)\simeq0.3$--$0.4$ at larger distances. It does not
depend on $p^{*}$; it is carried by correlated pairs, with one mixed pair expected
against the 37 observed at $r^{*}<2.5\fm$, $p^{*}<1\GeV$; and it is absent at stage 4,
Table~\ref{tab:reg4}. These pairs make up $2.6\%$ of the correlated pairs in the
kinematic window in Pb--Pb, against $0.34\%$ in $pp$, where the uncorrelated component is
estimated from like-sign pairs, as we discuss now.

\begin{table*}[t]
\centering
\renewcommand{\arraystretch}{1.25}
\begin{tabular}{l c c @{\hspace{1.5em}} c c @{\hspace{1.5em}} c c}
\toprule
 & \multicolumn{2}{c}{Pb--Pb, $D^{0}\bar D^{*0}$ ($c\bar c$)} & \multicolumn{2}{c}{Pb--Pb, $D^{0}D^{*0}$ ($cc$)} & \multicolumn{2}{c}{$pp$, $\sigma_{pp}$ (nb)} \\
\cmidrule(lr){2-3} \cmidrule(lr){4-5} \cmidrule(lr){6-7}
Region & same event & mixed & same event & mixed & $c\bar c$ & $cc$ \\
\midrule
$r^{*}<2.5\fm$, $p^{*}<0.6\GeV$ & $1.64$ (11) & $0.015$ (0.1) & $<0.56$ (0)  & $0$ (0)       & $0.76$ & $0$ \\
$r^{*}<5\fm$, $p^{*}<0.6\GeV$   & $2.38$ (16) & $0.030$ (0.2) & $<0.56$ (0)  & $0$ (0)       & $2.04$ & $0$ \\
$r^{*}<10\fm$, $p^{*}<0.6\GeV$  & $3.12$ (21) & $0.104$ (0.7) & $0.38$ (2)   & $0.131$ (0.7) & $4.29$ & $0$ \\
\midrule
full window, $f_{\rm comb}$     & \multicolumn{2}{c}{$0.967\pm0.005$} & \multicolumn{2}{c}{$0.986\pm0.006$} & & \\
\bottomrule
\end{tabular}
\caption{Stage 3, opposite-charm ($D^{0}\bar D^{*0}$, $c\bar c$) and like-sign
($D^{0}D^{*0}$, $cc$) pairs, both with their charge conjugates, in the window
$15\le\pTp\le50\GeV$, $|y|\le1.6$. Pb--Pb: $N_{\rm thr}^{\rm PbPb}/T_{AA}$ (same event) and $N^{\rm comb}/T_{AA}$
(mixed) in nb, with the number of same-event pairs, or the corresponding expected
number of mixed pairs, in parentheses;
$1\,101\,500$ events for $c\bar c$ and $871\,500$ for $cc$. With no pair, the $95\%$
C.L. upper limit is given. Last row: $f_{\rm comb}=N^{\rm comb}/N_{\rm thr}^{\rm PbPb}$,
Eq.~\eqref{eq:mix}, over the whole window (all $r^{*}$ and $p^{*}$). $pp$: cross
sections of the same regions.}
\label{tab:like}
\end{table*}

\begin{table*}[t]
\centering
\renewcommand{\arraystretch}{1.25}
\begin{tabular}{l c @{\hspace{1.5em}} r c @{\hspace{1.5em}} r c @{\hspace{1.5em}} c}
\toprule
 & & \multicolumn{2}{c}{$pp$} & \multicolumn{2}{c}{Pb--Pb} & \\
\cmidrule(lr){3-4} \cmidrule(lr){5-6}
$r^{*}$ (fm) & Volume fraction & Pairs & Fraction of $\sigma_{pp}$ & Pairs & Fraction of $N_{\rm thr}^{\rm PbPb}$ & $R_{AA}(X)$ \\
\midrule
$0$--$0.5$    & $0.008$ & 4   & $0.014$ & 1  & $0.027$ & $4.2\pm5.8$ \\
$0.5$--$1$    & $0.056$ & 22  & $0.070$ & 12 & $0.324$ & $10.2\pm5.8$ \\
$1$--$1.5$    & $0.152$ & 30  & $0.123$ & 9  & $0.243$ & $4.3\pm2.4$ \\
$1.5$--$2$    & $0.296$ & 56  & $0.383$ & 6  & $0.162$ & $0.93\pm0.45$ \\
$2$--$2.5$    & $0.488$ & 43  & $0.409$ & 9  & $0.243$ & $1.30\pm0.56$ \\
\midrule
$0$--$1.5$    & $0.216$ & 56  & $0.207$ & 22 & $0.595$ & $6.3\pm2.4$ \\
$1.5$--$2.5$  & $0.784$ & 99  & $0.793$ & 15 & $0.405$ & $1.12\pm0.36$ \\
$0$--$2.5$    & $1$     & 155 & $1$     & 37 & $1$     & $2.20\pm0.51$ \\
\bottomrule
\end{tabular}
\caption{Stage 3, $D^{0}\bar D^{*0}$ pairs with $r^{*}<2.5\fm$ and $p^{*}<1\GeV$, in
the window $15\le\pTp\le50\GeV$, $|y|\le1.6$, in shells of $r^{*}$. Volume fraction:
$(r_{2}^{3}-r_{1}^{3})/2.5^{3}$. Pairs: number of same-event pairs. Fraction of
$\sigma_{pp}$ and of $N_{\rm thr}^{\rm PbPb}$: fraction of the $pp$ cross section
($2.50$~nb) and of the Pb--Pb yield ($N_{\rm thr}^{\rm PbPb}/T_{AA}=5.50$~nb) in the
shell. $R_{AA}(X)$: Eq.~\eqref{eq:Rdcpc}, with
Poisson uncertainties. Pb--Pb: $1\,101\,500$ events.}
\label{tab:rbins}
\end{table*}

A $D^{0}D^{*0}$ pair (and charge conjugate) contains two charm
quarks, which necessarily come from two different $c\bar c$ pairs. It has the same
masses, cuts and kinematics as a $D^{0}\bar D^{*0}$ pair, but it cannot come from a
single $c\bar c$ pair. Table~\ref{tab:like} compares the two charge combinations. In
Pb--Pb the like-sign pairs agree with the mixed-event expectation everywhere: no
like-sign pair is found at $r^{*}<5\fm$, $p^{*}<0.6\GeV$, where $16$ opposite-charm
pairs are observed against $0.2$ expected from mixing, and at $r^{*}<10\fm$ the $2$
like-sign pairs compare with $0.7$ expected, against $21$ and $0.7$ for opposite
charm. Over the whole kinematic window the mixing accounts for $98.6\%$ of the
like-sign yield. The remaining $1.4\pm0.6\%$ is compatible with like-sign pairs from
two $c\bar c$ pairs produced in the same nucleon--nucleon collision, which the mixing
counts as correlated: scaling their $pp$ cross section, $147$~nb out of $888$~nb for
opposite charm, with $R_{AA}^{\rm pair}=0.29$ of the full window gives $0.7\%$. The mixing
therefore reproduces the combinatorial background to the percent level. In $pp$
like-sign pairs at small $r^{*}$ are absent. This has two consequences. The excess is not an effect of the density or of the geometry of the Pb--Pb medium, which would act
on $cc$ pairs as well; and it is not an uncorrelated background missed by the mixing,
which would appear in the like-sign sample. It is made only of $c\bar c$ pairs with a
common origin.

We note that the $pp$ reference and Pb--Pb use different
hadronization settings (Sec.~\ref{sec:paciae-model}). We have repeated the $pp$
simulation with the Pb--Pb settings: the $pp$ cross section at short distances does not
change within the uncertainties, and the excess remains.

Let us now discuss the existence of overlapping mesons. Table~\ref{tab:rbins} resolves the region $r^{*}<2.5\fm$,
$p^{*}<1\GeV$ in $r^{*}$. In $pp$ the pairs fill it uniformly: the fraction of the cross
section in each shell follows its volume, and $r^{*}<1.5\fm$ holds $21\%$ of the cross
section for $22\%$ of the volume. In Pb--Pb, $22$ of the $37$ pairs, $60\%$ of the
yield, have $r^{*}<1.5\fm$, with a maximum at $0.5$--$1\fm$, where the shell contains
$32\%$ of the yield for $6\%$ of the volume. The excess is thus concentrated where the
two mesons are at a distance comparable with their own size: $R_{AA}(X)=6.3\pm2.4$ at
$r^{*}<1.5\fm$, against $1.12\pm0.36$ at $1.5\le r^{*}<2.5\fm$ and $0.33\pm0.10$ at
$2.5\le r^{*}<5\fm$. It is present at all relative momenta,
$R_{AA}(X)=3.2\pm2.3$ for $p^{*}<0.6\GeV$ and $8.9\pm3.8$ for $0.6\le p^{*}<1\GeV$ at
$r^{*}<1.5\fm$, and the split in $p^{*}$ is the same as in $pp$: $5$ and $17$ pairs in
Pb--Pb, $11$ and $45$ in $pp$.

A mechanism that is plausible in PACIAE, and consistent with all
the tests above, is the formation of low-mass $c\bar c$ strings. In Pb--Pb the partons
go through the partonic cascade before the strings are formed. When a $c$ and a $\bar c$
end up at the two ends of the same color-singlet string with a mass close to the
$D\bar D^{*}$ threshold, the string can only break into two hadrons, a $D$ and a
$\bar D^{*}$. This gives the observed pattern: the two mesons are produced at the same
point, so $r^{*}\lesssim1$--$1.5\fm$; $p^{*}$ is fixed by the string mass above
threshold, with no preference for small values; the pair is correlated by construction
and has opposite charm content. In $pp$ the $c$ and the $\bar c$ are usually attached to
different strings and the mechanism is rare; in the dense partonic system of Pb--Pb, the
rescattering and the string formation can favor short $c\bar c$ singlets. This is
recombination at the level of string formation, not coalescence with thermal partons.
We have not isolated the strings in the event record, so this remains an interpretation;
it is supported by the charge, correlation, distance and stage dependence of the
excess, and by its independence of the $pp$ hadronization.

From this discussion we conclude that, whatever its origin, a pair at $r^{*}\lesssim1.5\fm$ is not a
molecule: the two mesons overlap, and the description of the $X(3872)$ as a bound state of
two mesons does not apply at distances comparable with
the size of the mesons themselves. The
sharp-cut DCPC, Eq.~\eqref{eq:dcpcours}, counts these pairs all the same. A minimal
correction is a hard core, $r^{*}\ge r^{*}_{\min}$: with $r^{*}_{\min}=1.5\fm$ the
molecular region gives $R_{AA}(X)=0.59\pm0.16$ ($16$ pairs), and with
$r^{*}_{\min}=2.5\fm$, $0.42\pm0.14$, instead of $0.73\pm0.18$. The excess also lies outside the picture behind Eq.~\eqref{eq:pairbound}, in which the medium acts on pairs
whose relative motion is set as in vacuum: here the $D$ and the $\bar D^{*}$ are formed
together inside the medium, from a $c\bar c$ system whose evolution the partonic phase
has changed. In any case these pairs do not survive: they are separated by the hadronic
cascade, Table~\ref{tab:reg4}, and do not contribute to the $X(3872)$ yield for any
formation time.

\bibliographystyle{apsrev4-2}
\bibliography{molecule}

\end{document}